\documentclass[sigconf,nonacm]{acmart}
\AtBeginDocument{%
  \providecommand\BibTeX{{%
    Bib\TeX}}}

\usepackage{amsmath,amsfonts, amsthm}
\usepackage{algorithmic}
\usepackage{graphicx}
\usepackage{textcomp}
\usepackage{xcolor}
\usepackage{acronym}
\usepackage{subfig}
\usepackage{balance}
\usepackage{booktabs}
\usepackage{tabularx}
\usepackage{tcolorbox}
\usepackage{hyperref}
\usepackage{xurl} 

\newtheoremstyle{findingstyle}
    {0pt}                    
    {0pt}                    
    {\normalfont}            
    {0pt}                    
    {\bfseries}              
    {. }                     
    {0.0em}                  
    {}                       
\theoremstyle{findingstyle}

\newtheorem{findinginner}{Finding}[section]
\newenvironment{finding}
{\begin{tcolorbox}[
    colback=gray!10,              
    colframe=gray,                
    arc=5pt,                      
    boxrule=1pt,                  
    left=0pt,                     
    right=0pt,                    
    top=0pt,                      
    bottom=0pt,                   
    left skip=0pt,                
    right skip=0pt                
]%
\begin{findinginner}}
{\end{findinginner}%
\end{tcolorbox}}

\def\BibTeX{{\rm B\kern-.05em{\sc i\kern-.025em b}\kern-.08em
    T\kern-.1667em\lower.7ex\hbox{E}\kern-.125emX}}

\acrodef{PHY}{Physical}
\acrodef{RF}{Radio Frequency}
\acrodef{RFF}{Radio Frequency Fingerprinting}
\acrodef{RFFI}{Radio Frequency Fingerprint Identification}
\acrodef{ML}{Machine Learning}
\acrodef{DL}{Deep Learning}
\acrodef{BPSK}{Binary Phase Shift Keying}
\acrodef{SDR}{Software Defined Radio}
\acrodef{USRP}{Universal Software Radio Peripheral}
\acrodef{BPSK}{Binary Phase Shift Keying}
\acrodef{TED}{Time Error Detector}
\acrodef{FPGA}{Field Programmable Gate Array}
\acrodef{NN}{Neural Network}
\acrodef{CNN}{Convolutional Neural Networks}
\acrodef{AE}{Autoencoder}
\acrodef{CAE}{Convolutional Autoencoder}
\acrodef{DL}{Deep Learning}
\acrodef{IQ}{In-Phase and Quadrature}
\acrodef{MSE}{Mean Squared Error}
\acrodef{LogMSE}{Logarithmic Mean Squared Error}
\acrodef{ROC}{Receiver Operating Characteristics}
\acrodef{AUC}{Area Under the Curve}
\acrodef{TPR}{True Positive Rate}
\acrodef{FPR}{False Positive Rate}
\acrodef{TNR}{True Negative Rate}
\acrodef{FNR}{False Negative Rate}
\acrodef{sps}{samples per second}
\acrodef{ID}{In-Distribution}
\acrodef{OOD}{Out-Of-Distribution}
\acrodef{LLM}{Large Language Model}
\acrodef{SDR}{Software-Defined Radio}
\acrodef{MSE}{Mean Squared Error}
\acrodef{TAR}{True Acceptance Rate}
\acrodef{FAR}{False Acceptance Rate}
\acrodef{CFO}{Carrier Frequency Offset}
\acrodef{FFT}{Fast Fourier Transform}
\acrodef{AMR}{Automatic Modulation Recognition}
\acrodef{QAM}{Quadrature Amplitude Modulation}
\acrodef{SNR}{Signal-to-Noise Ratio}
\acrodef{AMC}{Adaptive Modulation and Coding}
\acrodef{MCS}{Modulation and Coding Scheme}
\acrodef{SIGINT}{Signals Intelligence}
\acrodef{EW}{Electronic Warfare}
\acrodef{ES}{Electronic Support}
\acrodef{CR}{Cognitive Radio}
\acrodef{DSA}{Dynamic Spectrum Access}
\acrodef{OSR}{Open Set Recognition}
\acrodef{OTA}{over-the-air}
\acrodef{RMS}{Root Mean Square}
    
\begin{document}

\title{SigInt at the Physical Layer: \\Blind Recognition of High-order Modulations}

\author{Gabriele Oligeri}
\affiliation{%
  \institution{College of Science and Engineering, Hamad Bin Khalifa University}
  \city{Doha}
  \country{Qatar}}
\email{goligeri@hbku.edu.qa}

\author{Ingrid Huso}
\affiliation{%
  \institution{College of Science and Engineering, Hamad Bin Khalifa University}
  \city{Doha}
  \country{Qatar}}
\email{ihuso@hbku.edu.qa}

\author{Savio Sciancalepore}
\affiliation{%
  \institution{Eindhoven University of Technology}
  \city{Eindhoven}
  \country{Netherlands}}
\email{s.sciancalepore@tue.nl}

\thispagestyle{plain}
\pagestyle{plain}

\begin{abstract}
Automatic Modulation Recognition (AMR) is often motivated by spectrum monitoring, signal intelligence, and electronic warfare. However, it is typically modeled under assumptions that differ from those faced by a blind (non-cooperative) observer of the communication link. In this setting, the observer should infer the modulation of transmitted signals without relying on synchronization, prior protocol knowledge, or the availability of all modulation orders during training. The feasibility of AMR under these constraints has not been systematically evaluated by the literature, particularly for the high-order QAM modulations adopted by modern communication standards. In this work, we collect over-the-air measurements of eight modulation orders, from 4-QAM to 1024-QAM, using software-defined radios in cable, line-of-sight, and non-line-of-sight conditions. We first analyze the discriminative power of the state-of-the-art cumulant $C_{42}$ and then evaluate a one-class autoencoder operating directly on raw \ac{IQ} observations. Our results show that, in this setting, the $C_{42}$ cannot reliably separate modulation orders beyond 16-QAM, regardless of observation time. In contrast, the autoencoder trained on a single modulation order recognizes all considered modulations with an AUC of at least 0.993 from only 8 ms of signal, while also outperforming a state-of-the-art open-set classifier. These findings demonstrate that the modulation order is identifiable from raw physical-layer observations even by a blind observer in realistic conditions, exposing a physical source of information leakage.
\end{abstract}

\maketitle

\section{Introduction}
\label{sec:intro}

\ac{AMR} aims to infer the modulation format of a received signal directly from its \ac{PHY}-layer observations. The problem has a long history in the signal-processing literature, from the decision-theoretic and feature-based classifiers surveyed in~\cite{azzouz1996amr, dobre2007survey}, through the likelihood-based~\cite{wei2000ml, hameed2009likelihood} and higher-order statistics approaches~\cite{swami2000}, to the current generation of \ac{DL} classifiers that operate directly on raw \ac{IQ} samples~\cite{oshea2016cnn, oshea2018ota, meng2018amc, peng2019constellation}. For most of the last two decades, the motivating application domains were cognitive radios and dynamic spectrum access~\cite{haykin2005cr}, where a secondary user must sense the spectrum, recognize the waveform of the primary user, and adapt its own transmission accordingly~\cite{rajendran2018distributed, zhou2020survey, huynhthe2021survey}. 
These applications implicitly assume a cooperative or semi-cooperative setting in which the receiver ultimately aims to decode the observed transmission. In these scenarios, the modulation is one of several parameters used to recover the transmitted information. However, \ac{AMR} can also be considered as a reconnaissance capability used by a party that is not the intended recipient of the transmission~\cite{hutchins2011killchain, al-sada_mitre_2024}. A blind (non-cooperative) observer might use \ac{AMR} to infer the properties of a transmission without access to the protocol state, synchronization information, frame structure, or higher-layer context available to the intended receiver. For such an observer, modulation recognition is not only a supporting function of reception, but a source of information in its own right. This perspective arises in several real-world scenarios, e.g., regulatory authorities may monitor spectrum usage to identify unauthorized transmissions; security analysts may inspect wireless networks for suspicious activity, and \ac{SIGINT} or \ac{EW} systems may collect radio-frequency observations for reconnaissance purposes~\cite{dobre2007survey, darpa2017rfmls}. In such applications, the modulation order can reveal information about the sophistication, throughput requirements, operating conditions, and capabilities of the transmitter. However, unlike an intended receiver, a blind observer cannot assume access to synchronization signals, protocol headers, cryptographic context, or other side information from which the modulation could be derived. Consequently, modulation recognition must be performed directly from physical-layer observations before any decoding is possible.

The extent to which blind \ac{AMR} is feasible in real-world communication systems remains unclear. Contemporary wireless and satellite standards increasingly rely on high-order \ac{QAM} schemes to maximize spectral efficiency. Examples include 256-QAM and 1024-QAM in IEEE 802.11be (Wi-Fi 7)~\cite{ieee80211be}, 256-QAM in 5G NR~\cite{3gpp38214}, and amplitude-phase constellations with up to 256 points (256-APSK) in DVB-S2X~\cite{etsi302307dvbs2x}. As the constellation order increases, neighboring symbols become more densely packed and the statistical differences between adjacent orders become progressively smaller~\cite{oshea2018ota}. Distinguishing between high-order modulations therefore becomes substantially more challenging than separating lower-order constellations such as BPSK and QPSK. Existing datasets and experimental studies do not fully address this gap. 
Widely adopted benchmarks such as RadioML predominantly focus on relatively low-order modulations~\cite{oshea2016cnn, oshea2018ota}, while datasets including higher-order constellations, such as Sig53~\cite{boegner2022sig53}, are generated synthetically. Synthetic datasets are valuable for developing and benchmarking machine-learning algorithms, but they cannot fully capture the impairments introduced by real radio hardware, synchronization errors, implementation non-idealities, and real-world propagation conditions. At the same time, experimental \ac{AMR} studies based on over-the-air measurements never consider constellation orders beyond 256-QAM (see Sect.~\ref{sec:related_work}). Therefore, the current literature does not investigate the feasibility of real-world high-order modulation recognition under the constraints faced by a blind observer. In particular, it is unclear to what extent an observer can reliably distinguish modulation orders ranging from 16-QAM to 1024-QAM directly from raw IQ observations, without assuming prior synchronization to the communication link and without relying on the availability of all possible modulation orders during training.

{\bf Contribution.} In this paper, we investigate to what extent a blind observer equipped with a \ac{SDR} can identify high-order \ac{QAM} constellations of modern standards from raw \ac{IQ} samples, without synchronization and without any knowledge of the modulation orders it has not observed. We provide the following contributions:
\begin{itemize}
\item We collect measurements of eight \ac{QAM} orders, from 4- to 1024-\ac{QAM}, transmitted and received by USRP radios over an RF cable, a $2$\,m LoS link, and a $6.9$\,m NLoS link;
\item We show that, under the assumption of a blind observer, the reference statistic of feature-based \ac{AMR} (the cumulant $C_{42}$), cannot reliably identify any order $M \ge 16$;
\item We design a classifier based on an \ac{AE} trained on a single order, consistent with the knowledge of a blind observer, which recognizes every order up to 1024-\ac{QAM} with an \ac{AUC} of at least $0.993$ from $8$~ms of signal and outperforms $C_{42}$ for every $M \ge 16$, also under injected noise;
\item We quantify the observation budget: one frame ($2\,000$ \ac{IQ} samples, $1$\,ms duration) is sufficient to recognize 1024-\ac{QAM} with an AUC of about $0.99$;
\item We extend the classifier to a bank of \acp{AE}, one for each known order, and demonstrate that it outperforms the state-of-the-art open-set scheme in~\cite{Chen2023} for every order in a realistic non-line-of-sight (NLoS) office environment.
\end{itemize}

{\bf Roadmap.} The remainder of this paper is organized as follows. Sect.~\ref{sec:adversary_model} defines the adversary model. Sect.~\ref{sec:scenario} describes the measurement set-up and the acquisition procedure. Sect.~\ref{sec:statistical_analysis} analyzes the discrimination capability of the $C_{42}$ statistic in the presence of nuisance parameters. Sect.~\ref{sec:autoencoder_recognition} presents the \ac{AE}-based classifier and evaluates its separability in nominal conditions, its robustness to noise, its comparison with $C_{42}$, and the number of \ac{IQ} samples it requires. Sect.~\ref{sec:open_set_recognition} addresses open-set recognition in the office environment and compares our solution with the state of the art. Sect.~\ref{sec:related_work} reviews the related literature, and finally, Sect.~\ref{sec:conclusion} draws the conclusion.

\section{Adversary model}
\label{sec:adversary_model}

The adversary we consider in this work is a blind observer, i.e., a passive receiver, equipped with an \ac{SDR}, who is not an intended recipient of the transmission and has no prior knowledge of it. The adversary samples the radio frequency spectrum, but knows neither the communication technology, nor the frame structure, nor the identifiers and keys of the link, and is not synchronized to it. It can record the modulation orders it aims to recognize, but not the others. Hence, it cannot even read the modulation order from the \ac{PHY} header, which is transmitted as a modulated signal at a standard-specific position, often scrambled with user-specific identifiers~\cite{ieee80211ax, 3gpp38214}. 
The adversary cannot rely on demodulating the signal with multiple candidate constellations and selecting the correct one afterward. Indeed, any received sample sequence can be projected onto an arbitrary constellation, producing valid symbols regardless of whether the assumed modulation matches the one actually transmitted. Without prior knowledge of the frame structure, synchronization signals, or other side information, the adversary has no direct means to determine whether a demodulation hypothesis is correct. Therefore, the modulation order must be inferred directly from the received IQ samples, without first decoding the transmission.
In this context, the adversary also seeks to minimize the observation window $N$ required for a decision. Since preambles, headers, and reference signals are typically modulated independently of the payload constellation, they provide little or no information about the modulation order. Therefore, a transmitter aware of the adversary could reduce the payload-to-frame duration ratio, limiting the fraction of samples that reveal the constellation and forcing the observer to operate on shorter informative intervals. To capture this worst-case condition, the test frames used in our measurements devote only 20\% of their duration to payload symbols (Sect.~\ref{sec:scenario}). We derive the resulting lower bound on the observation window in Sect.~\ref{sec:required_iq_samples}.

\section{Scenario and Measurement Set-up}
\label{sec:scenario}
 
We designed our measurement campaign to collect raw modulated waveforms (\ac{IQ} samples), spanning eight QAM orders, under three propagation conditions: (i) a cable link, in which the transmitter and the
receiver are connected through a coaxial cable and a fixed attenuator; (ii) a line-of-sight (LoS) \ac{OTA} link, in which the two radios are separated by 2\,m in an office room; and (iii) a non-line-of-sight (NLoS) \ac{OTA} link, in which the two radios are located in two different offices, approx. $6.9$\,m apart, with the direct path obstructed by walls and furniture. Transmitter and receiver hardware, software, and every configurable parameter are the same for all the measurements, and the configurations differ only in the physical medium between the RF ports. We use the first two configurations to characterize the statistical baseline and the one-class classifier (Sects.~\ref{sec:statistical_analysis} and~\ref{sec:autoencoder_recognition}), while we use the third one to assess open-set recognition in a real deployment (Sect.~\ref{sec:open_set_recognition}). In the following, unless otherwise stated, we refer to the LoS link as the wireless configuration and to the NLoS link as the NLoS configuration.
 
{\bf Hardware and Software.}  The transmitter is an Ettus Research USRP~X310, while the receiver is a USRP~X410, each connected through Ethernet to a host computer running MATLAB R2026a with the Communications Toolbox Support Package for USRP Radio (\texttt{comm.SDRuTransmitter} and \texttt{comm.SDRuReceiver} System objects). Both radios are tuned to a carrier frequency $f_c = 900$\,MHz. The X310 operates from its 200\,MHz master clock with an interpolation factor of 100 and the X410 from its 250\,MHz master clock with a decimation factor of 125, so the host-side complex-baseband sample rate is $F_s = 2$\,MS/s at both ends. We set the programmable front-end gains to 5\,dB at the transmitter and 35\,dB at the receiver, and kept them constant across all acquisitions and configurations. The radios share no external frequency reference or pulse-per-second signal: each operates from its internal oscillator, so the received signal is affected by a \ac{CFO}, a sampling-clock offset, and independent phase noise at the two ends. 
 
\begin{figure}
 \centering
 \includegraphics[width=\columnwidth, angle = 0,trim = 0mm 60mm 0mm 50mm]{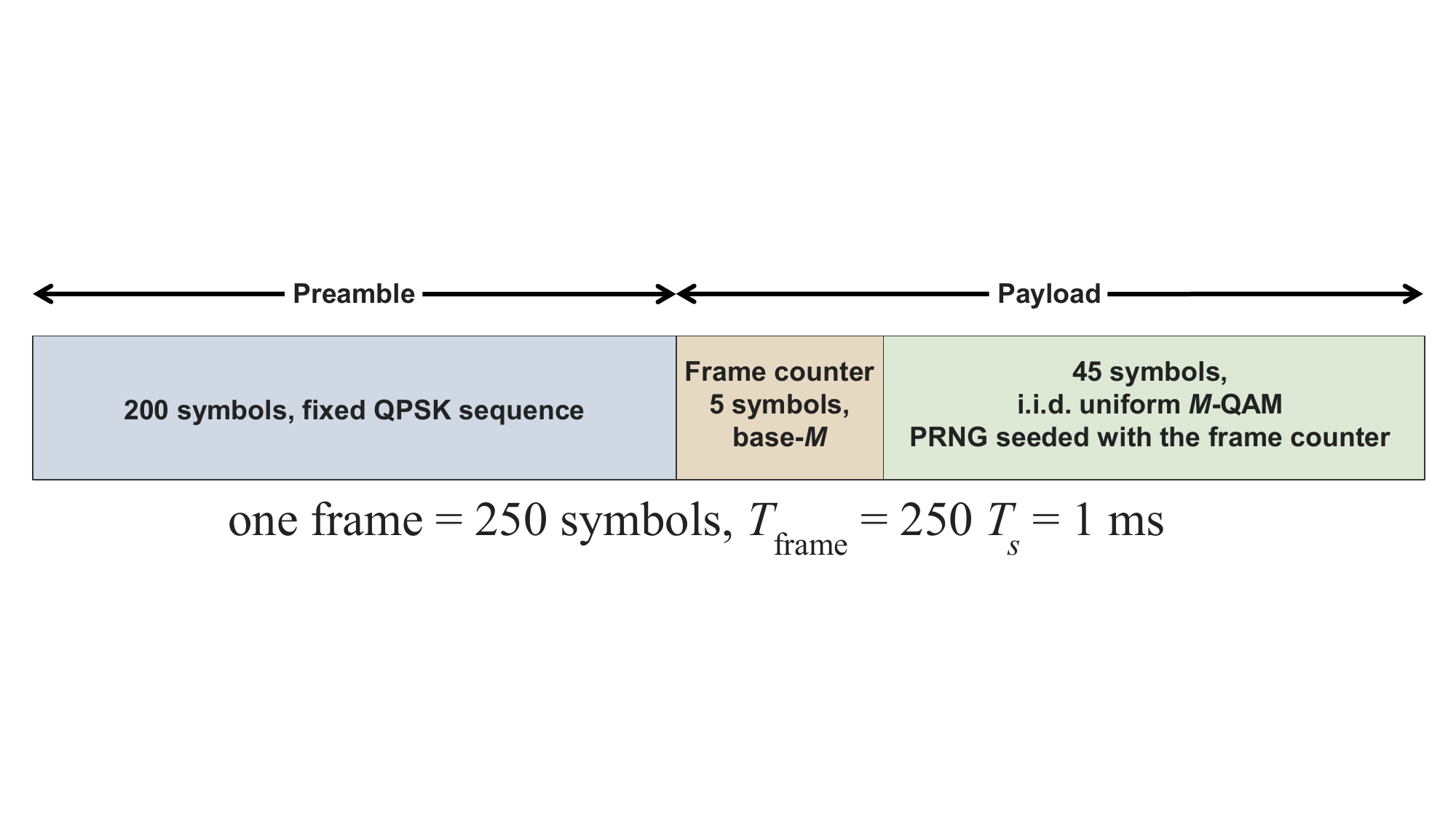}
 \caption{Frame structure of the test transmissions. The preamble and the frame counter are used only by the diagnostic receiver, to verify that each record contains the intended transmission.}
 \label{fig:frame_structure}
\end{figure}

{\bf Waveform and Frame Structure.} The transmitted signal is a linear, memoryless $M$-ary QAM ($M$-QAM) with Gray mapping and unit average symbol energy. We consider eight alphabet sizes, collected in the set $\mathcal{M} = \{4,\allowbreak 16,\allowbreak 32,\allowbreak 64,\allowbreak 128,\allowbreak 256,\allowbreak 512,\allowbreak 1024\}$, with square constellations for even $\log_2 M$, and cross constellations for $M = 32$, $128$, and $512$. The modulation order is the only quantity we varied between acquisitions. We shaped symbols using a square-root raised-cosine (SRRC) filter with roll-off $\beta = 0.5$ and a span of 10 symbols, operating at $L = 8$ samples per symbol; therefore, the symbol rate is $R_s = F_s/L = 250$\,kBd ($T_s = 4$\,$\mu$s) and the occupied bandwidth is $B = (1+\beta) R_s = 375$\,kHz, independent of $M$. The receiver applies the matched SRRC filter, so the overall pulse satisfies the Nyquist criterion for zero inter-symbol interference at the ideal sampling instants. Thus, the recorded 2\,MHz complex baseband contains the 375\,kHz signal together with the surrounding receiver noise. We organized the signal into frames of 250 symbols, i.e., $T_{\mathrm{frame}} = 1$\,ms, transmitted back-to-back without gaps for the whole acquisition. Figure~\ref{fig:frame_structure} represents the considered frame structure.
Each frame consists of a fixed 200-symbol QPSK preamble, known to the diagnostic receiver described below solely for link quality monitoring purposes, followed by a 50-symbol payload drawn from the $M$-QAM set. The first five payload symbols encode a frame counter as a base-$M$ number (modulo $M^5$); the remaining 45 symbols are independent and uniformly distributed over the alphabet, produced by a pseudo-random generator seeded with the frame counter. Therefore, the payload of any frame can be regenerated at the receiver, and we exploit this for the symbol-level verification at the receiver side. {\em We stress that the frame structure is used only for ground-truth verification during the measurement campaign}. As discussed in Sect.~\ref{sec:adversary_model}, the observer (receiver) considered throughout our data analysis (Sects.~\ref{sec:statistical_analysis}--\ref{sec:open_set_recognition}) has no knowledge of the frame boundaries, preamble, or frame counter, and processes only raw IQ samples. Since the preamble is identical for every modulation order, information about the order is carried exclusively by the payload, which occupies 20\% of the frame. This choice represents a conservative condition for the observer (see Sect.~\ref{sec:required_iq_samples}).
 
\begin{figure}
 \centering
 \includegraphics[width=\columnwidth, angle = 0,trim = 0mm 0mm 0mm 0mm]{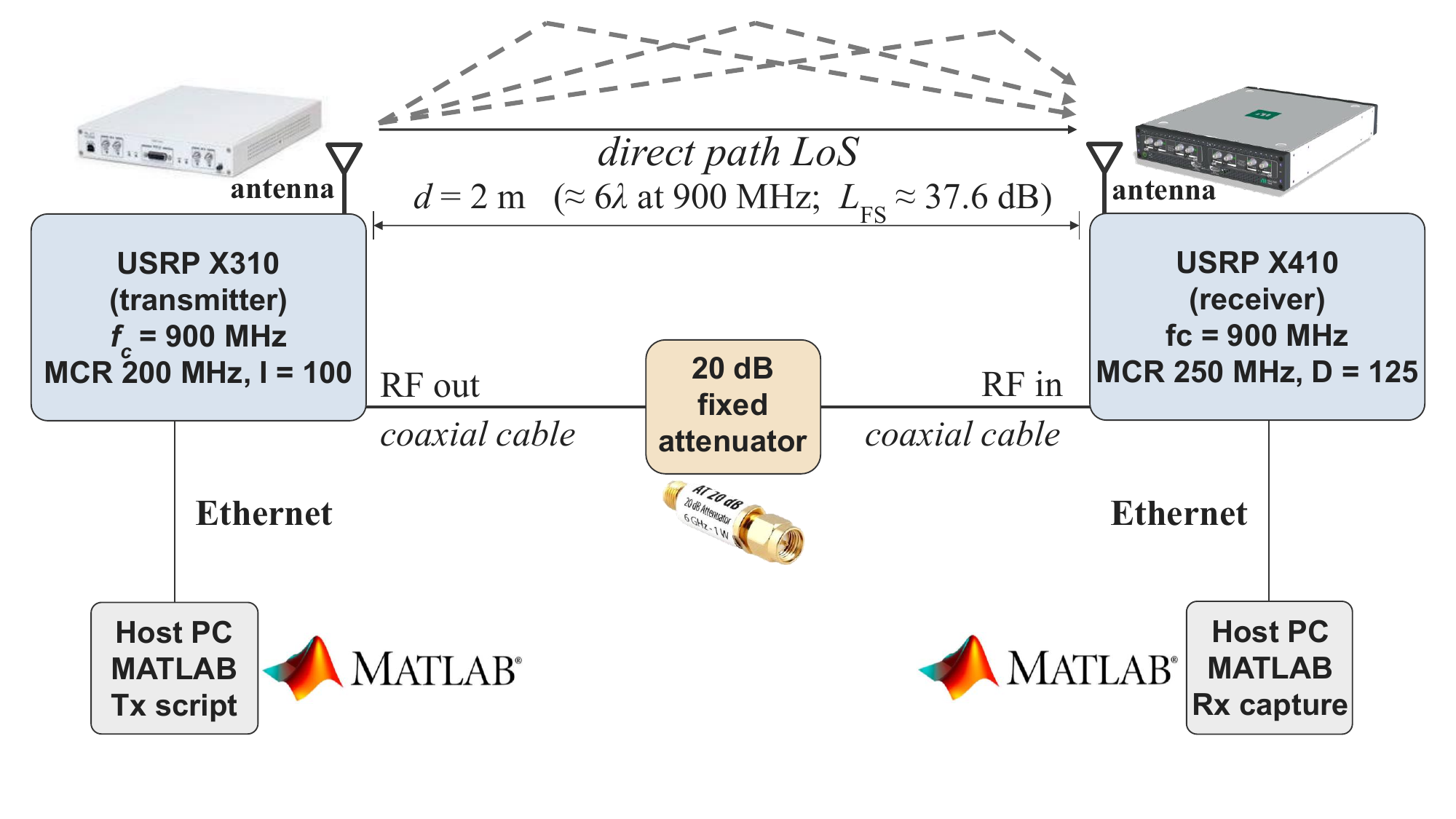}
 \caption{Measurement set-up of the RF-cable and LoS configurations, involving either a coaxial cable or a wireless connection between the transmitter and the receiver.}
 \label{fig:setup}
\end{figure}

{\bf RF-Cable Link.} In the first configuration, we connected the RF output of the X310 to the RF input of the X410 through a coaxial cable and a 20\,dB fixed attenuator, as depicted in Fig.~\ref{fig:setup}. The attenuator brings the received power within the linear operating region of the X410 front end at the selected gain and protects the low-noise amplifier from overdrive. The total path loss is 20\,dB plus the insertion loss of the cable, estimated as a fraction of a decibel at 900\,MHz. The cable link is shielded from the surrounding environment: there is no multipath propagation, no fading, and no external interference, and the received waveform is affected only by the impairments of the two transceivers, namely digital-to-analog and analog-to-digital conversion, oscillator phase noise, CFO and sampling-clock offset, I/Q imbalance, local-oscillator leakage, amplifier non-linearity, and thermal noise. Measurements collected in this configuration characterize the implementation baseline of the transmitter--receiver pair and serve as the reference against which we compare the \ac{OTA} measurements.

{\bf Wireless LoS Link.} In the second configuration, we replaced the RF cable with two antennas. As depicted in Fig.~\ref{fig:setup}, we placed the radios 2\,m apart in a furnished office room with the direct path between the antennas unobstructed (LoS configuration). At 900\,MHz, the wavelength is $\lambda = 33.3$\,cm, so the separation corresponds to $6\lambda$, and the receiver is well within the far field of the antennas. The free-space path loss at this distance is $L_{\mathrm{FS}} = 20\log_{10}(4\pi d/\lambda) \approx 37.6$\,dB; thus, the link loss exceeds that of the RF-cable configuration by roughly 17\,dB and, as the receiver gain is unchanged, the received power is lower.

{\bf Acquisition Procedure.} For each modulation order and configuration, we set the transmitter script to the desired $M$ and started the measurement, after which the transmitter streams frames continuously. The receiver streams the 2\,MS/s complex baseband into blocks of 140\,000 samples (70\,ms, i.e., 70 frames) and stores every block exactly as delivered by the radio, in double-precision complex format, without gain control, filtering or synchronization of any kind at capture time. The blocks flagged by the driver as affected by a host-side overflow are discarded, so a record is a sequence of internally contiguous 70\,ms blocks. The nominal duration of an acquisition is 100 seconds, which yields about $2 \times 10^{8}$ complex samples, or $10^{5}$ frames. We verified link integrity offline through a conventional single-carrier receiver chain applied to the stored records, which include: automatic gain control; FFT-based coarse \ac{CFO} estimation (10\,Hz); SRRC matched filtering with decimation to 2 samples per symbol; Gardner non-data-aided symbol-timing recovery (normalised loop bandwidth $10^{-4}$, damping factor 1); decision-directed carrier-phase recovery (normalised loop bandwidth $10^{-2}$, damping factor 1); preamble correlation for frame detection; a 7-tap recursive-least-squares (RLS) linear equalizer (reference tap 4, forgetting factor 0.99) trained on the preamble of each frame; removal of the residual DC offset and RMS normalisation of the payload; and Gray demapping. We use the decoded frame counter to regenerate the transmitted payload and to compute the symbol error rate of each record. Since a symbol error rate well below that of a random guess, i.e., $1 - 1/M$, can be obtained only when the frames are detected and the demodulator is configured with the order actually transmitted, this check also validates the label of each record. The resulting symbol error rate is, on average, 0.17 for both the cable and the wireless link for $M \ge 512$, while it is close to zero for the others. {\em We stress that all subsequent processing operates on the raw stored samples; the demodulation chain is used only as a diagnostic tool of the link.} 
 
\section{Statistical analysis}
\label{sec:statistical_analysis}

\begin{figure}
 \centering
 \setlength{\tabcolsep}{2pt}
 \begin{tabular}{@{}cc@{}}
  \includegraphics[width=0.48\columnwidth, height=0.31\columnwidth, keepaspectratio, clip, trim = 27.5 251.5 53 266.5]{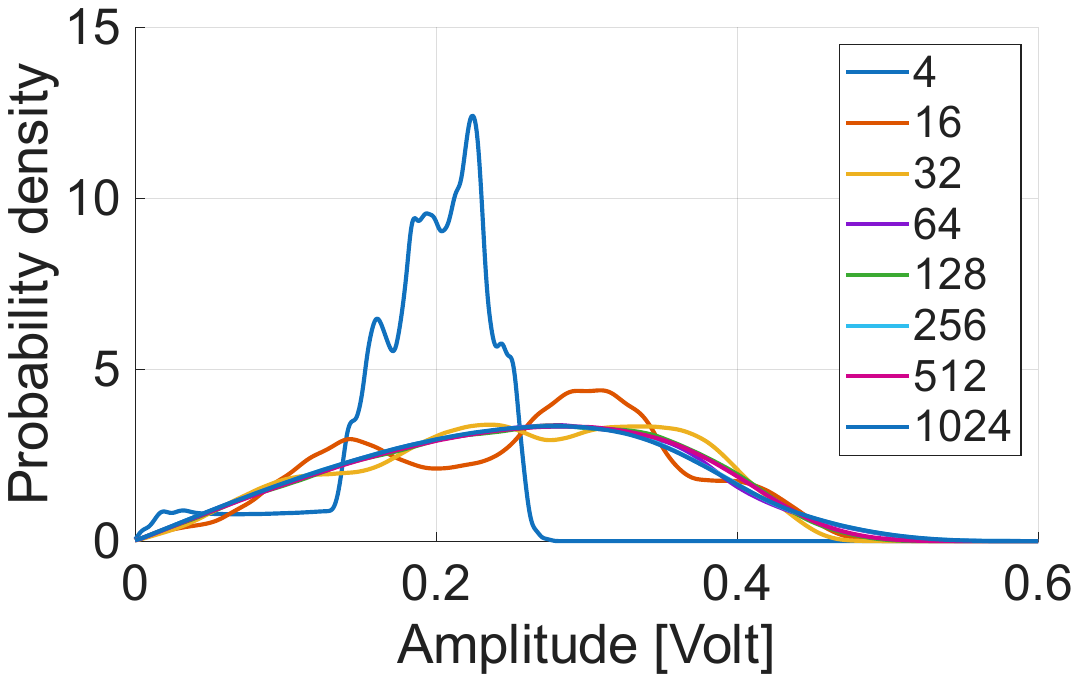} &
  \includegraphics[width=0.48\columnwidth, height=0.31\columnwidth, keepaspectratio, clip, trim = 21 251.5 68 267.5]{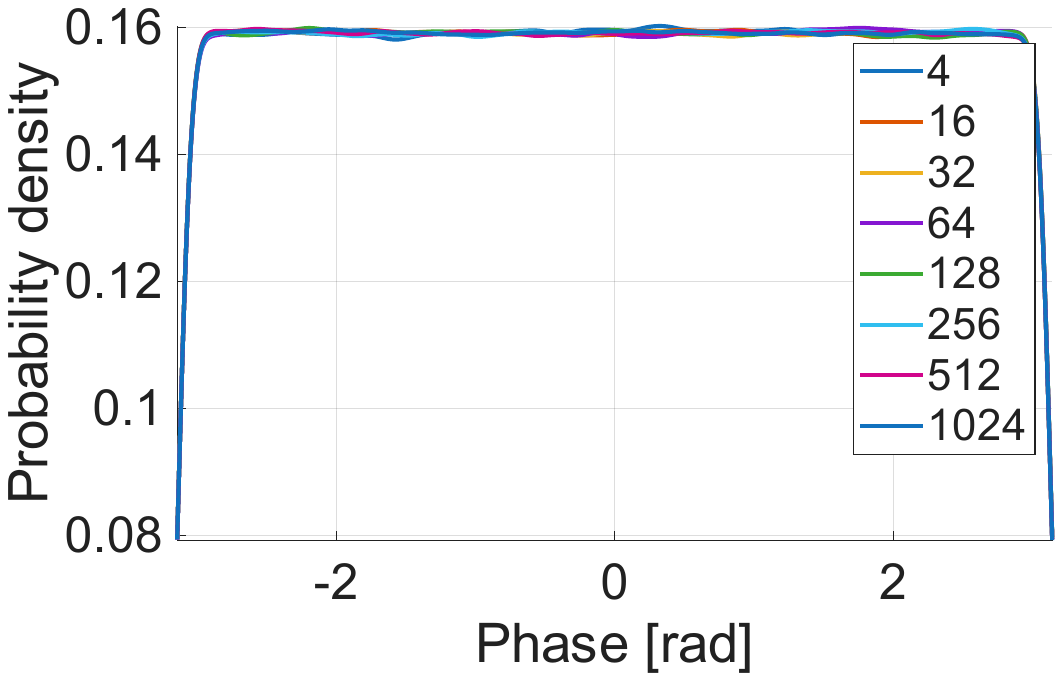} \\
  {\footnotesize (a)} & {\footnotesize (b)} \\
 \end{tabular}
 \caption{RF-cable setup: probability density function associated with the amplitude (a) and the phase (b) of the IQ samples representing the last 45 symbols of the frame (recall Fig.~\ref{fig:frame_structure}), located through the frame timing of the diagnostic receiver.}
 \label{fig:pdf_cable}
\end{figure}

\begin{figure}
 \centering
 \setlength{\tabcolsep}{2pt}
 \begin{tabular}{@{}cc@{}}
  \includegraphics[width=0.48\columnwidth, height=0.31\columnwidth, keepaspectratio, clip, trim = 27.5 251.5 53 266.5]{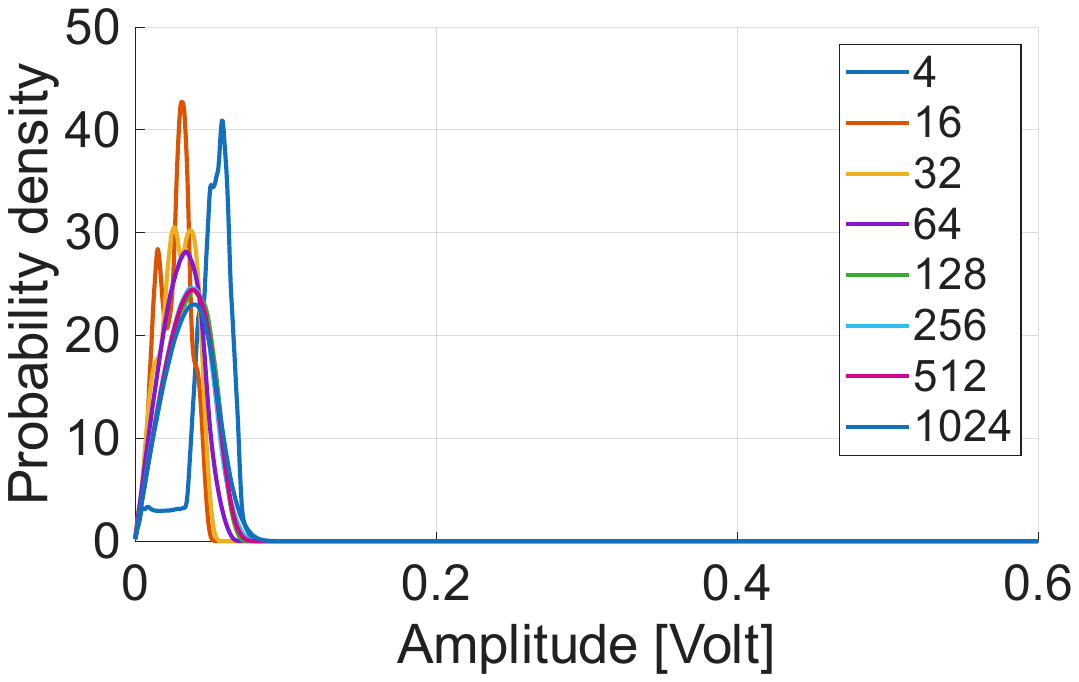} &
  \includegraphics[width=0.48\columnwidth, height=0.31\columnwidth, keepaspectratio, clip, trim = 21 251.5 68 266.5]{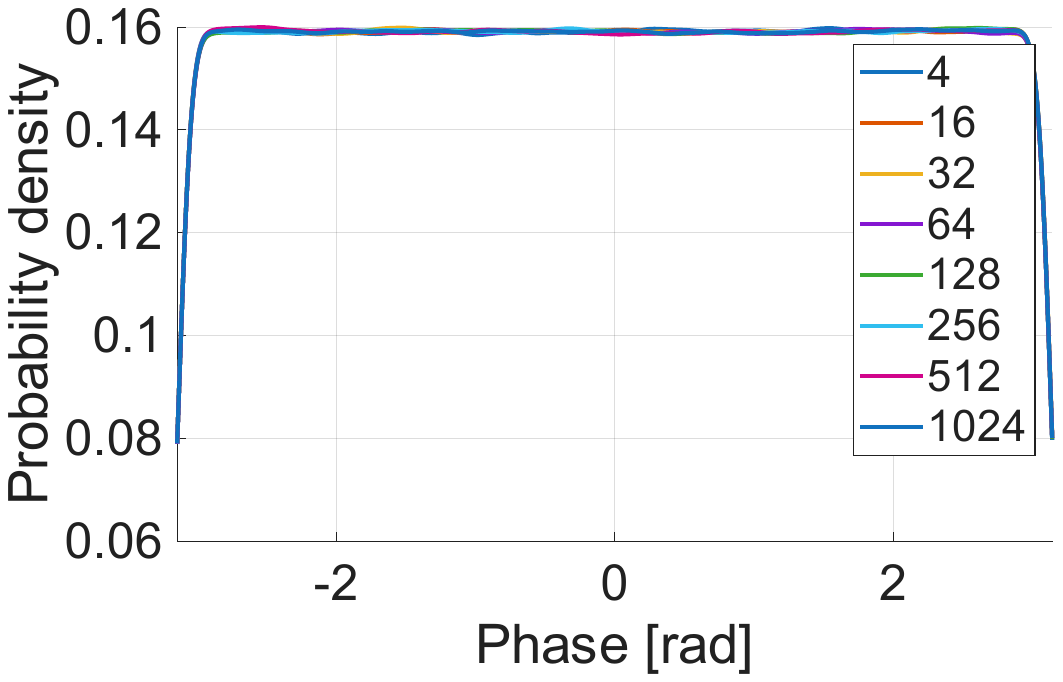} \\
  {\footnotesize (a)} & {\footnotesize (b)} \\
 \end{tabular}
 \caption{Wireless setup: probability density function associated with the amplitude (a) and the phase (b) of the IQ samples representing the last 45 symbols of the frame (recall Fig.~\ref{fig:frame_structure}), located through the frame timing of the diagnostic receiver.}
 \label{fig:pdf_radio}
\end{figure}
\begin{figure*}[t]
 \centering
 \setlength{\tabcolsep}{6pt}
 \begin{tabular}{@{}cc@{}}
  \includegraphics[height=0.30\textwidth, clip, trim = 22.5 251.5 66 271]{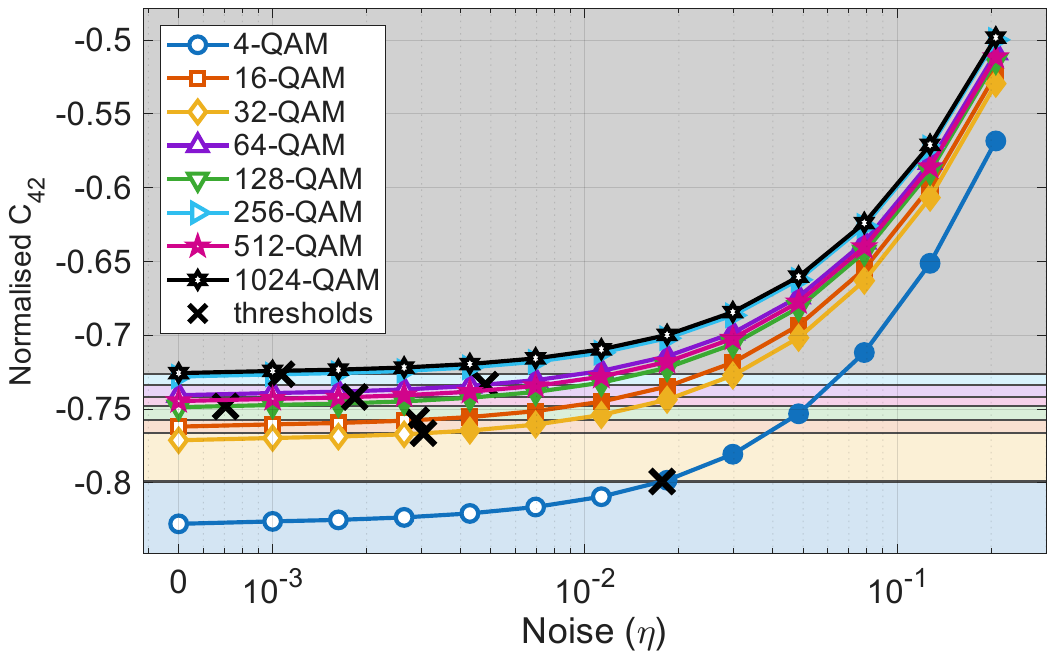} &
  \includegraphics[height=0.30\textwidth, clip, trim = 37 235 66 260.4]{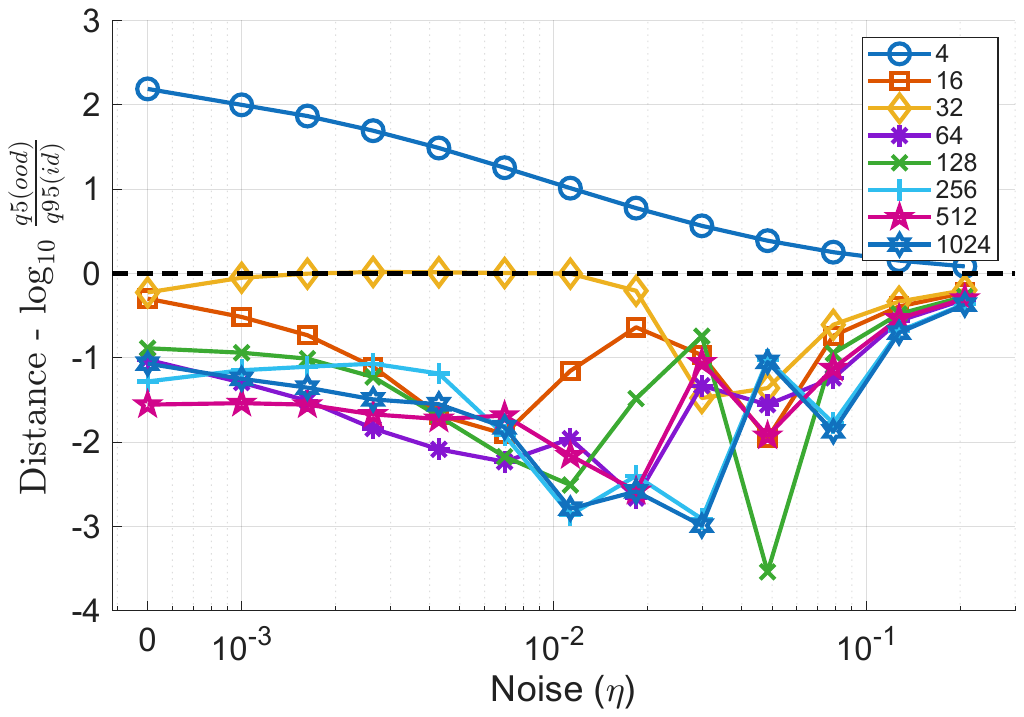} \\
  {\footnotesize (a)} & {\footnotesize (b)} \\
 \end{tabular}
 \caption{Normalized $C_{42}$ of the raw received samples versus the injected noise power $\eta$ (0: no added noise), RF-cable configuration. (a) Class means; shaded bands: nearest-mean decision regions calibrated without added noise; filled markers: misassigned class; crosses: first misassignment. (b) Marginal distance $D$, Eq.~\eqref{eq:marginal}, with $s = d$, for each reference order; positive values (above the dashed line) denote separable orders.}
 \label{fig:stat_disc}
\end{figure*}

{\bf Amplitude and phase.}  Figures~\ref{fig:pdf_cable} and~\ref{fig:pdf_radio} report the probability density functions of the amplitude (a) and the phase (b) of the IQ samples associated with the last 45 symbols of the frame, for the RF-cable and wireless configurations, respectively. We highlight that the analysis takes into account the IQ samples associated with the symbols, and such samples have been located through the frame timing provided by the diagnostic receiver of Sect.~\ref{sec:scenario}, so as to isolate the $M$-QAM portion of each frame. Thus, the two figures serve only to describe the received constellations and, as discussed before, none of the detectors considered in the following sections relies on such information. In both configurations, the amplitude distributions mirror the structure of the underlying modulation orders. The only constant-envelope constellation, i.e., 4-QAM, exhibits a narrow distribution concentrated around a single amplitude value. Instead, the orders $M \ge 16$ are characterized by largely overlapping profiles, since the growing number of amplitude levels merges into a quasi-continuous distribution. The two configurations differ mainly in scale: the wireless link concentrates the probability mass of the values at amplitudes roughly one order of magnitude smaller than the RF-cable link, thus producing correspondingly narrower and taller distributions. Conversely, the phase is uniformly distributed over $[-\pi, \pi)$ for every order and in both configurations. We note that the time-varying rotation induced by the \ac{CFO} and the phase noise make the received constellation circularly symmetric, thereby removing any information about the modulation order from the phase. As a consequence, the statistical discrimination of the order shall rely on rotation-invariant, amplitude-related statistics.

{\bf RF-cable VS Wireless.} The received samples can be expressed as $r[n] = \rho e^{j\phi[n]} x[n] + w[n]$, where $x[n]$ are the transmitted samples, $\phi[n]$ the phase rotation due to the \ac{CFO} and phase noise, $w[n]$ the receiver noise and $\rho^2 = \frac{G_{tx}G_{rx}}{A}$, where $G_{tx}$ and $G_{rx}$ are the transmitter and receiver gains, and $A$ is the attenuation associated with the considered link (either wireless or cable). Assuming a high SNR link, we have $|r| = \rho|x|$; thus, the ratio $\frac{\rho_w}{\rho_c}$ between the wireless and the cable link follows Eq.~\ref{eq:scaling}:
\begin{equation}
  \frac{\rho_w}{\rho_c} = \sqrt{\frac{A_c}{A_w}} = 10^{-(A_w - A_c)_{dB}/20} = 10^{-\Delta A/20}. 
  \label{eq:scaling}
\end{equation}
$\Delta A$, i.e., the difference between the attenuations in the wireless and cable link, can be estimated by recalling the setup description (Sect.~\ref{sec:scenario}), where $A_c = 20$~dB and $A_w \approx 37.6$~dB. Therefore, $\Delta A \approx 17.6$~dB, yielding $\frac{\rho_w}{\rho_c} \approx 10^{-17.6/20} \approx 0.13$. This result aligns with the qualitative analysis from Fig.~\ref{fig:pdf_cable}(a) and Fig.~\ref{fig:pdf_radio}(a), where the average amplitudes are about 0.3 and 0.03 (attenuation ratio of 0.1). 

{\bf Statistical discriminability.} The amplitude distributions overlap for every order $M \ge 16$ (Fig.~\ref{fig:pdf_cable}), but overlap alone does not imply indistinguishability. For $n$ independent observations drawn from two distinct densities $f_a \neq f_b$, the minimum error probability $P_e$ of a binary test satisfies $P_e \le \tfrac{1}{2}\rho^{\,n}$, where $\rho = \int \sqrt{f_a f_b} < 1$ is the Bhattacharyya coefficient~\cite{kailath1967}. Therefore, the error vanishes exponentially in $n$, regardless of the overlap. Instead, the limiting factor of a statistical classifier is its knowledge of the class distributions: when these depend on quantities that are unknown at the receiver, such as the SNR, the gain, the channel or the transceivers' state, it becomes relevant to compare the separation of the classes and the displacement induced by these nuisance parameters. In the following, we investigate this comparison, motivate the statistics used to execute it, and apply it to our dataset. 

Let $T$ be a scalar statistic computed on a block of $N$ received samples, and let $\mu_M(\theta) = \mathbb{E}[T \mid M, \theta]$ denote its mean for the order $M$ under the nuisance parameter $\theta$, hereafter referred to as the \emph{class mean}, where each modulation order constitutes a class. A nearest-mean classifier calibrated at a reference condition $\theta_0$ assigns a block of samples with statistic $t$ to $\arg\min_{M \in \mathcal{M}} |t - \mu_M(\theta_0)|$. Ranking the reference means in increasing order, the decision region of each class is the interval bounded by the midpoints between its reference and those of its two neighbors. We define the displacement of class $M$ induced by the nuisance as in Eq.~\ref{eq:shift}:
\begin{equation}
  \Delta_M(\theta) = \mu_M(\theta) - \mu_M(\theta_0).
  \label{eq:shift}
\end{equation}
Let $g_M$ be the distance between $\mu_M(\theta_0)$ and the adjacent reference lying in the direction of $\Delta_M$ ($g_M = \infty$ if no such reference exists). We define the discrimination ratio $R_M(\theta)$ as in Eq.~\ref{eq:RM}:
\begin{equation}
  R_M(\theta) = \frac{|\Delta_M(\theta)|}{g_M}. 
  \label{eq:RM}
\end{equation}
Since the boundary lies at $g_M/2$, a chunk of class $M$ is assigned to a different modulation order whenever $R_M(\theta) > 1/2$. Two properties make $R_M$ suitable for our analysis. First, it is defined on the means of $T$ and, thus, it measures a bias, not an estimation error. The variance associated with the size of the considered chunk of samples decreases as $1/N$ and can be made arbitrarily small by increasing the size of the chunk, whereas $\Delta_M$ does not depend on $N$. Therefore, a value $R_M > 1/2$ 
indicates that the bias moves the class mean into the decision region of a different modulation order, causing a systematic misclassification that cannot be removed by increasing the observation time (or chunk size). 
Second, $R_M$ requires only the first moment of $T$, not its distribution, and thus it can be evaluated directly from the measurements.

In the following, we adopt a state-of-the-art normalized fourth-order cumulant from~\cite{swami2000}, estimated on each chunk as in Eq.~\ref{eq:c42}:
\begin{equation}
  C_{42} =
  \frac{\langle |x|^4 \rangle - |\langle x^2 \rangle|^2}
       {\langle |x|^2 \rangle^2} - 2 ,
  \label{eq:c42}
\end{equation}
where $\langle\cdot\rangle$ denotes the average over the chunk after removal of its mean. 
Since $x \mapsto \rho e^{j\phi}$, every term of Eq.~\eqref{eq:c42} scales as $\rho^4$, and a constant phase is removed by the modulus. Moreover, a time-varying rotation, as produced by the CFO and the phase noise, does not affect $|x|$ while affecting only $\langle x^2\rangle$, which disappears for circularly-symmetric constellations regardless of the rotation. Hence, neither the attenuation nor the absence of carrier synchronization affects $C_{42}$, {\em which depends only on the shape of the amplitude distribution}. These features motivate the use of $C_{42}$ as a standard in cumulant-based modulation classification~\cite{swami2000}. We compute the $C_{42}$ on the raw stored samples, without any synchronization, divided into non-overlapping chunks of $N = 16\,000$ samples ($8$\,ms). We estimate the class means on the first $70\%$ of each record, and use the remaining $30\%$ as test chunks. Each chunk spans eight frames (much longer than the lower bound $N_{\min}$ derived later in Sect.~\ref{sec:required_iq_samples}), and contains exactly $3\,200$ payload samples.  We set the chunk size to a multiple of $L$ (samples per symbol), so ensuring that all symbol-phase offsets $\tau=n \bmod L$ are equally represented within each chunk. This choice avoids a bias in the estimated amplitude distribution, which varies across the symbol interval: $\tau = 0$ corresponds to the ideal sampling instant, while the other offsets sample the pulse transitions between symbols. We subtract the mean of the IQ samples of each chunk (i.e., its DC component) before computing $C_{42}$, which yields a single scalar value per chunk. Then, we estimate the class mean of each order by averaging these scalar values over its chunks, i.e., $\hat{\mu}_M(\theta) = \frac{1}{N_c}\sum_{j=1}^{N_c} C_{42}^{(j)}$, where $C_{42}^{(j)}$ is the statistic computed on the $j$-th of the $N_c$ chunks of the order $M$. To test the robustness of this metric, we added White Gaussian noise to the samples collected in both configurations (RF cable and wireless), with a power equal to a fraction $\eta$ of the signal power $P$, for $\eta$ between $0$ and $0.2$. Fig.~\ref{fig:stat_disc}(a) reports the class means $\hat{\mu}_M$ of $C_{42}$ as a function of the injected noise power for the RF-cable configuration. We also mark the nearest-mean decision regions calibrated without added noise (shaded bands) and the noise power at which each modulation order leaves its region, i.e., $R_M(\theta) > 1/2$ (crosses). In the absence of added noise, the seven orders $M \ge 16$ are confined within an interval of approximately $0.045$ (from $-0.77$ to $-0.73$), whereas the 4-QAM, the single constant-envelope constellation in our set, lies approximately $0.055$ below its closest order (32-QAM). Consequently, the decision regions of the orders $M \ge 16$ are very tight, with widths on the order of $10^{-2}$ or smaller. The wireless configuration (not shown for brevity) exhibits the same qualitative behavior. Thus, the bands separating the modulation orders are very tight compared to the displacement induced by nuisance parameters that are beyond the control of the receiver.
Therefore, although the noise-free class means of the metric $C_{42}$ are distinct, a standard statistical approach does not guarantee high discrimination of orders $M \ge 16$.

To assess separability at the chunk level, and to enable a direct comparison with the subsequent DL-based approach (Sect.~\ref{sec:autoencoder_recognition}), we cast the statistical approach as an \ac{ID} versus \ac{OOD} detection problem. Accordingly, we take each modulation order in turn as the reference $M_R \in \mathcal{M}$ (ID), while all the orders in $\mathcal{M} \setminus \{M_R\}$ are considered as \ac{OOD}. Moreover, we map each chunk to a non-negative score $s$, which increases with the dissimilarity between the chunk and the reference. For the statistical approach, we define the score as the distance $s = d = |C_{42} - \mu_{M_R}(\theta_0)|$ between the statistic of the chunk and the reference mean. Denoting by $s_{\mathrm{ID}}$ and $s_{\mathrm{OOD}}$ the scores of the ID and OOD chunks, respectively, we quantify the separation between the two classes through the marginal distance $D$ of Eq.~\ref{eq:marginal}:
\begin{equation}
  D = \log_{10}\frac{q_{0.05}(s_{\mathrm{OOD}})}{q_{0.95}(s_{\mathrm{ID}})},
  \label{eq:marginal}
\end{equation}
where $q_{p}(\cdot)$ denotes the $p$-quantile of the score distribution. A positive $D$ implies that there is a common threshold on $s$ that correctly scores as {\em positive} at least $95\%$ of the ID chunks while correctly scoring {\em negative} at least $95\%$ of the OOD chunks. $D = 1$ corresponds to a complete separation between the two quantiles. Moreover, since $D$ is invariant to any scaling of the score, it allows a direct comparison between detectors whose scores have different units, such as the $C_{42}$ distance and the reconstruction error of the classifier presented in Sect.~\ref{sec:autoencoder_recognition}. We report in Figure~\ref{fig:stat_disc}(b) the marginal distance $D$ as a function of the injected noise power. The 4-QAM (blue circles) is the only order exhibiting a positive marginal distance over the whole range: $D$ decreases with the noise power, becoming negligible only at the largest value considered ($\eta \approx 0.2$). The 32-QAM (orange diamonds) remains approximately at the boundary of separability, without ever becoming positive, and then drops. All the other orders exhibit a negative marginal distance for every noise power, even without added noise: thus, the $95$th percentile of the ID distances exceeds the $5$th percentile of the OOD distances, and no threshold on $C_{42}$ can isolate these orders from the others. Finally, for $\eta \ge 10^{-1}$, the curves of all the orders converge, since the noise drives every class towards the Gaussian value of $C_{42}$, thus making the ID and OOD distances similar.

\begin{finding}
    Our analysis demonstrates that a purely statistical descriptor ($C_{42}$) does not discriminate modulations of order $M \ge 16$ in both the RF-cable and the wireless scenarios. Only 4-QAM, the only constant-envelope constellation, can be identified, thus making the statistical approach unsuitable for identifying higher-order modulations in real-world communications.
\end{finding}

\section{Autoencoder-based Recognition}
\label{sec:autoencoder_recognition}

\subsection{Feature Extraction and Classifier Design}
\label{sec:feature_extraction}

{\bf Feature extraction.} For each modulation order, we partition the received IQ stream into non-overlapping blocks of $n = 10^{3}$ complex samples, i.e., $0.5$~ms at the considered sampling rate of $2$~MS/s. We first scale each block $\mathbf{x} \in \mathbb{C}^{n}$ to unit \ac{RMS}, i.e., $\mathbf{x} \leftarrow \mathbf{x} / \sqrt{\langle |x|^{2} \rangle}$, where $\langle\cdot\rangle$ denotes the average over the block, and compute all the features below on the scaled block. We apply this step because every feature is invariant to a scaling of the received signal, such as the one produced by the gains of the transceivers and by the attenuation of the link, which are unknown to a passive observer: the features depend only on the shape of the distribution of the samples, which the attenuation affects only through the SNR. For each scaled block $\mathbf{x}$, we compute a feature vector $\mathbf{f} \in \mathbb{R}^{43}$ composed of two groups of statistics. The first group comprises the marginal statistics, namely minimum, maximum, mean, median, standard deviation, skewness, kurtosis, $5$th and $95$th percentiles, and \ac{RMS}. We evaluate each statistic on the four real-valued sequences $\Re\{x\}$, $\Im\{x\}$, $|x|$, and $\angle x$, i.e., the real, imaginary, modulus and phase of the complex symbols, respectively, thus yielding $40$ features. We also log-transform the standard deviation, kurtosis, and RMS to compress their dynamic range. The second group comprises three phase-invariant statistics, namely $|C_{20}|$, $|C_{40}|$, and $C_{42}$, computed after removing the DC offset and normalizing the block to unit power ($C_{21} = 1$), as per Eq.~\ref{eq:cumulants}:
\begin{equation}
C_{20} = M_{20}, \quad C_{40} = M_{40} - 3 M_{20}^{2}, \quad C_{42} = M_{42} - |M_{20}|^{2} - 2,
\label{eq:cumulants}
\end{equation}
with $M_{pq} = \langle x^{p-q} (x^{*})^{q} \rangle$ $p$-th order moment with $q$ conjugations. 

{\bf Normalization and sequencing.} We standardize each feature as $\tilde{f}_i = (f_i - \mu_i)/\sigma_i$, where $\mu_i$ and $\sigma_i$ are the sample mean and standard deviation of the $i$-th feature, estimated on the training set of the reference modulation order $M_R$ only. Then, we apply the same constants to the samples of every other order, so that all test data are expressed in the coordinate system of the reference class, and no information on the \ac{OOD} classes leaks into the preprocessing. Finally, we group consecutive feature vectors into non-overlapping chunks $\mathbf{F} \in \mathbb{R}^{43 \times T}$ of $T = 16$ vectors, each spanning $1.6 \cdot 10^{4}$ IQ samples ($8$~ms), while discarding incomplete trailing chunks. Therefore, a decision applies to a chunk of eight frames containing $3\,200$ payload samples.

{\bf Autoencoder structure.} We adopt a one-class formulation, in which we train an autoencoder (AE) for each reference order $M_R$ exclusively on the chunks of that order. The AE processes each column of $\mathbf{F}$ independently using one-dimensional convolutions with a unit kernel, i.e., it operates as a multilayer perceptron applied to each feature vector, with weights shared across the $T$ time steps. The encoder maps the $43$ input features to $32$ hidden units, each layer followed by layer normalization and a ReLU activation. It also includes a linear bottleneck that compresses the representation into a latent space of dimension $d = 8$. The decoder mirrors the encoder, expanding the latent vector to $32$ and $43$ hidden units (each followed by layer normalization and ReLU), and terminates with a linear output layer of $43$ units that returns the reconstruction $\hat{\mathbf{F}}$. 

{\bf Training and classification.} For each modulation order, we split the IQ record before the feature extraction phase. The first $70\%$ of the samples form the training set and the remaining $30\%$ the test set. Thus, the training set and the ID test set of $M_R$ are disjoint, consecutive portions of the same recording, whereas the OOD test chunks come from the recordings of the other orders. We train the AE of $M_R$ on the training set of $M_R$ with the Adam optimizer (learning rate $10^{-3}$, mini-batch size $32$, $200$ epochs) by minimizing the mean squared reconstruction error, whereas the test set of $M_R$ provides the in-distribution (ID) chunks. At test time, we use as the anomaly score the reconstruction error of each chunk, $e(\mathbf{F}) = \frac{1}{43\,T}\|\mathbf{F} - \hat{\mathbf{F}}\|_{\mathrm{F}}^{2}$, i.e., the squared error averaged over the $43$ features and the $T$ time steps. We attribute a chunk to $M_R$ (positive decision) if $e(\mathbf{F}) \le \tau$, and reject it (negative decision) otherwise, where $\tau$ is a decision threshold. We obtain the ID score distribution from the ID test set, whereas we compute the OOD distribution from the test chunks of all the remaining orders $M \in \mathcal{M} \setminus \{M_R\}$, never observed during training. The classifier, therefore, performs open-set recognition: it does not require any knowledge of the OOD classes, and a chunk generated by an unseen modulation is rejected rather than forced into one of the known classes.

\subsection{Separability in Nominal Conditions}
\label{sec:recon}
\begin{figure}[t]
 \centering
 \setlength{\tabcolsep}{2pt}
 \begin{tabular}{@{}cc@{}}
  \includegraphics[width=0.48\columnwidth, clip, trim = 19 168.2 53.5 201.5]{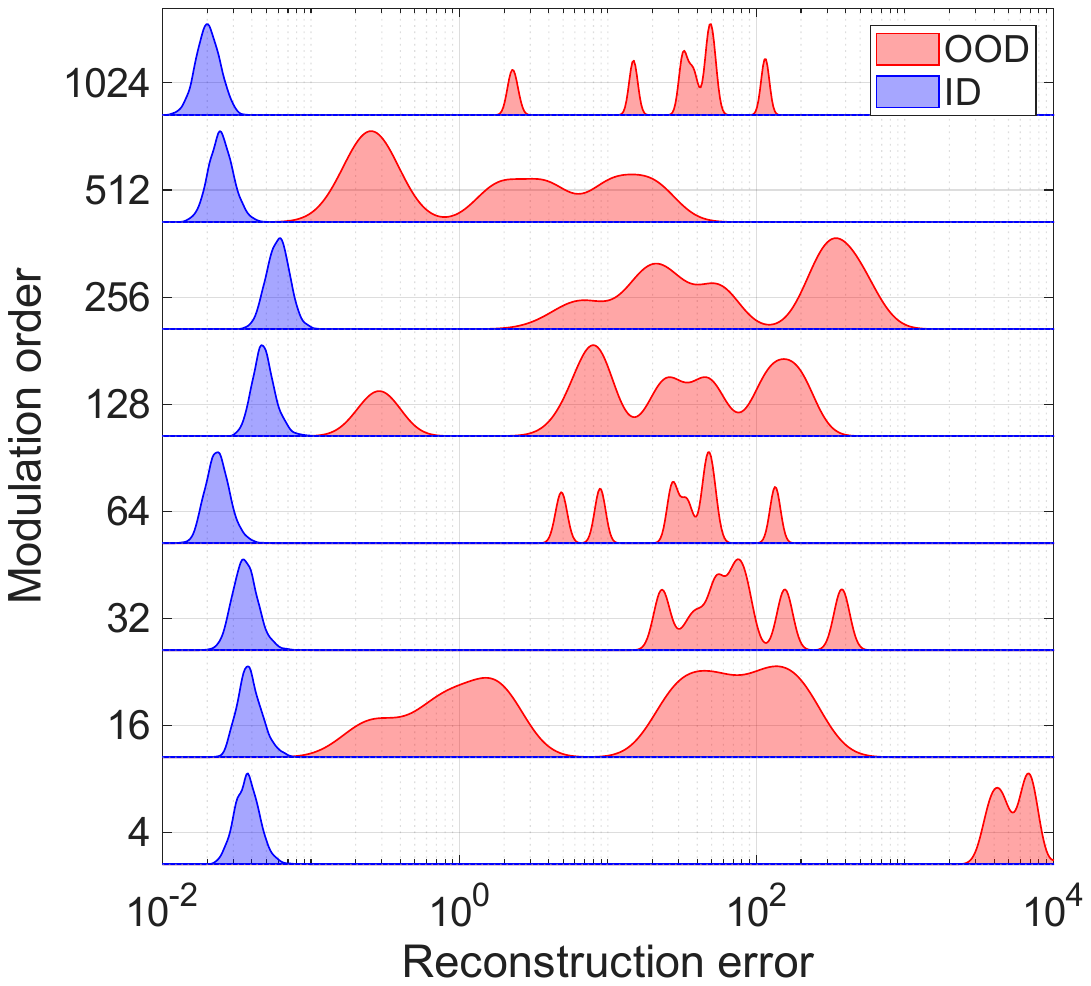} &
  \includegraphics[width=0.48\columnwidth, clip, trim = 19 168.2 53.5 201.5]{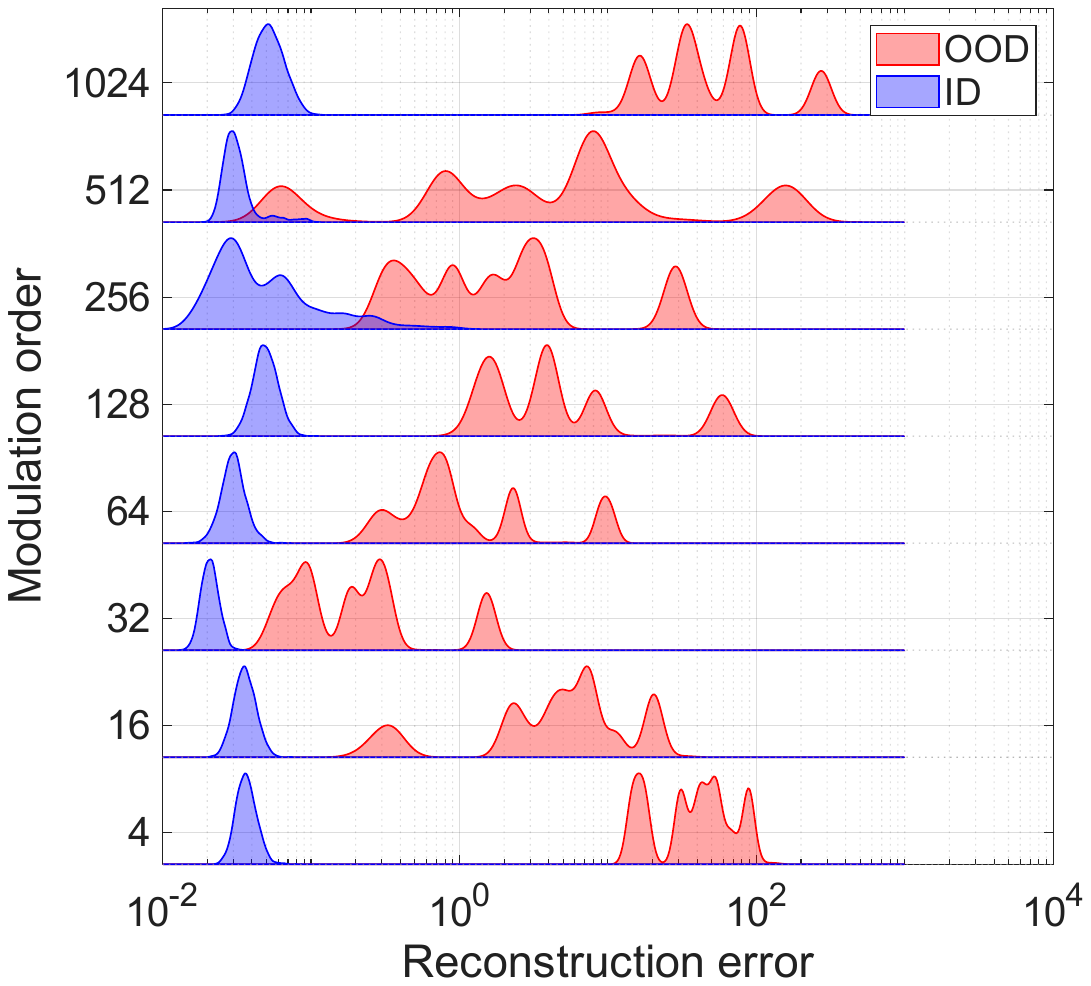} \\
  {\footnotesize (a)} & {\footnotesize (b)} \\
 \end{tabular}
 \caption{Probability mass function of the reconstruction error $e(\mathbf{F})$ of the ID (blue) and OOD (red) test chunks for each modulation $M_R$: (a) RF-cable and (b) wireless configuration.}
 \label{fig:recon}
\end{figure}
In this section, we provide a preliminary assessment of the classifier described in Sect.~\ref{sec:feature_extraction} on the measured data, without injected noise. Fig.~\ref{fig:recon}(a) and (b) report, for each reference order $M_R$ (vertical axis), the probability mass function of the reconstruction error $e(\mathbf{F})$ of the ID test chunks (blue) and of the OOD test chunks (red), for the RF-cable (a) and wireless (b) configurations, respectively. In both configurations, the ID errors are concentrated in a narrow interval, between approx. $10^{-2}$ and $10^{-1}$, independently of $M_R$. Thus, each AE reconstructs the chunks of its own order with comparable accuracy. Conversely, the OOD errors extend over several orders of magnitude, and their distribution reflects the superposition of the seven OOD modulation orders $M \in \mathcal{M} \setminus \{M_R\}$, each located at a different distance from the reference distribution $M_R$. As shown in Fig.~\ref{fig:recon}(a), over the RF cable the ID and OOD distributions are disjoint for every reference order. Thus, a simple threshold on $e(\mathbf{F})$ identifies all the orders in our set. This result contrasts with the statistical analysis of Sect.~\ref{sec:statistical_analysis}, where the marginal distance (Eq.~\eqref{eq:marginal}) computed on $C_{42}$ is negative for every $M \ge 16$ even without added noise (Fig.~\ref{fig:stat_disc}(b)). As per Sect.~\ref{sec:statistical_analysis}, the largest separation is still obtained for $M_R = 4$, whose OOD errors lie about five orders of magnitude above the ID ones.  
In the wireless setup (Fig.~\ref{fig:recon}(b)), the ID errors remain in the same interval, whereas the OOD distributions shift toward lower values. This occurs due to an additional attenuation of about $17.6$~dB, which reduces the SNR and increases $\sigma_i$, thereby increasing the reconstruction errors associated with the OOD chunks. 
Overall, this preliminary analysis indicates that, in nominal conditions (no injected noise and on chunks of $8$~ms), the AE-based classifier separates all the orders of the considered set, although with a smaller margin in the wireless scenario. 

\subsection{Robustness to Injected Noise}
\label{sec:robustness_to_injected_noise}

\begin{figure*}[t]
 \centering
 \setlength{\tabcolsep}{6pt}
 \begin{tabular}{@{}cc@{}}
  \includegraphics[height=0.30\textwidth, clip, trim = 34 252 67 268]{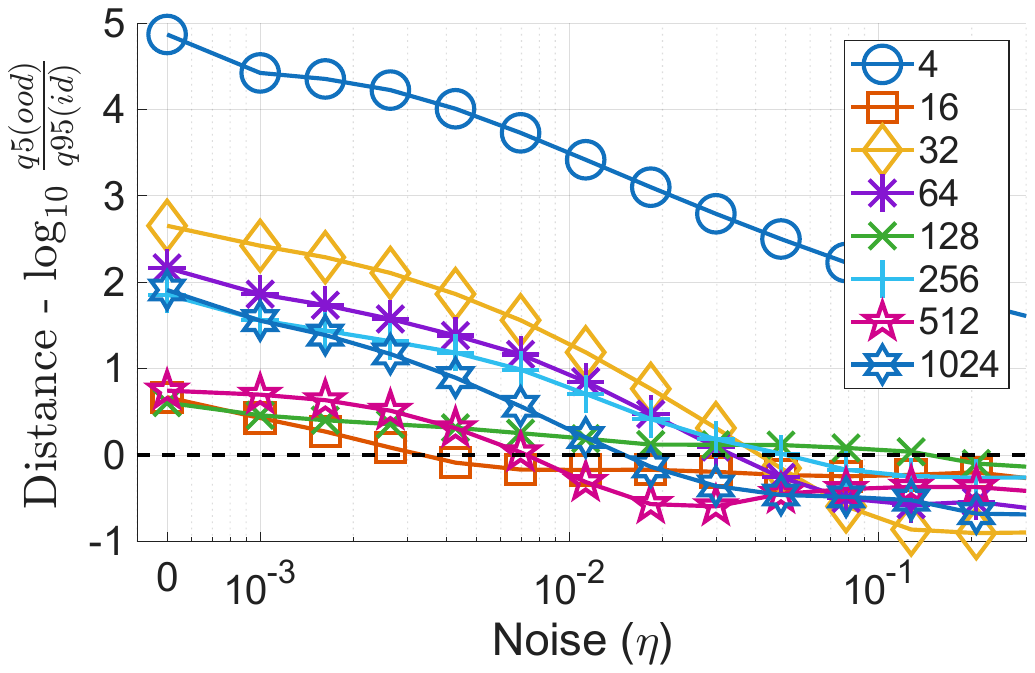} &
  \includegraphics[height=0.30\textwidth, clip, trim = 34 252 67 268]{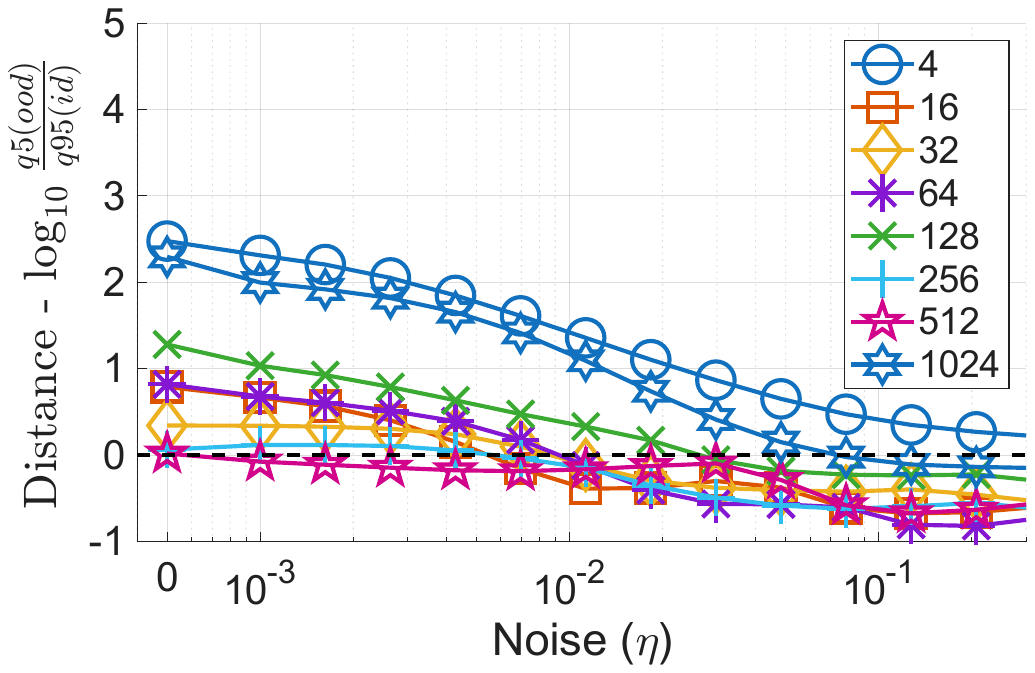} \\
  {\footnotesize (a)} & {\footnotesize (b)} \\
 \end{tabular}
 \caption{AE-based classifier: marginal distance $D$, Eq.~\eqref{eq:marginal}, with $s = e(\mathbf{F})$, as a function of the injected noise power $\eta$, for each reference order $M_R$: (a) RF-cable and (b) wireless configuration. Positive values (above the dashed line) denote separable orders.}
 \label{fig:dist_noise_ae}
\end{figure*}

To assess the robustness of the classifier against an SNR mismatch, i.e., a nuisance parameter beyond the control of the receiver, we inject noise into the test records according to the procedure adopted for $C_{42}$ in Sect.~\ref{sec:statistical_analysis}. We add complex white Gaussian noise with power $\eta P$, where $P$ is the power of the test record, to the IQ samples of the reference order and of all the OOD orders. We also rescale the noisy record by $1/\sqrt{1+\eta}$, to preserve its power, and extract the features as described in Sect.~\ref{sec:feature_extraction}. The AE and the standardization constants $\mu_i$ and $\sigma_i$ are those obtained on the noise-free training set, i.e., the classifier has no knowledge of the injected noise. To compute the noise level, we take the value $\eta = 0$ and $20$ logarithmically spaced values between $10^{-3}$ and $10$. For each reference order $M_R$ and noise level, we measure the separation between the ID and OOD chunks through the marginal distance (Eq.~\eqref{eq:marginal}), and use the reconstruction error as score, i.e., $s = e(\mathbf{F})$.

Figure~\ref{fig:dist_noise_ae}(a) reports $D$ as a function of $\eta$ for the RF-cable configuration. Without injected noise, $D$ is positive for every reference order, in agreement with Fig.~\ref{fig:recon}(a). 4-QAM exhibits the largest margin ($D \approx 4.9$), the orders $32$, $64$, $256$, and $1024$ lie between approximately $1.9$ and $2.7$, whereas $16$, $128$, and $512$ exhibit the narrowest margins ($D \approx 0.7$), i.e., the $5$th percentile of the OOD errors is about five times the $95$th percentile of the ID errors. As $\eta$ increases, $D$ decreases for every order. Indeed, the injected noise moves the ID chunks away from the model learned by the AE and, at the same time, drives the features of all the orders toward those of a Gaussian process, thus reducing the standardized deviations of the OOD chunks. In the wireless configuration (Fig.~\ref{fig:dist_noise_ae}(b)), the margins at $\eta = 0$ are smaller, consistent with Fig.~\ref{fig:recon}(b). $D \approx 2.4$ for 4-QAM and $2.3$ for 1024-QAM, between approximately $0.4$ and $1.3$ for the orders $16$, $32$, $64$, and $128$, whereas 256-QAM and 512-QAM lie at the boundary of separability ($D \approx 0$). Moreover, the curves are flatter at low noise levels than over the RF cable, e.g., the margin of 4-QAM decreases by about $0.15$ between $\eta = 0$ and $\eta = 10^{-3}$, against about $0.45$ over the RF cable. This occurs since, before significantly altering the features, the injected noise has to exceed the intrinsic noise of the wireless link, which is higher relative to the signal power. Compared with Fig.~\ref{fig:stat_disc}(b), where $C_{42}$ separates only 4-QAM over the RF cable, the AE separates all the orders without injected noise and, over the RF cable, preserves a positive margin for six out of eight orders up to $\eta \approx 10^{-2}$.

\subsection{Comparison with the $C_{42}$ Detector}
\label{sec:comparison_with_the_C42_detector}
In Table~\ref{tab:ae_vs_c42}, we report the comparison between the AE-based classifier and the $C_{42}$ detector of Sect.~\ref{sec:statistical_analysis}. 
\begin{table*}[t] 
\centering
\caption{One-vs-all detection of each modulation order $M$ by the autoencoder (AE) and the $C_{42}$ detector, on decisions of 16\,000 IQ samples. AUC: area under the ROC curve without injected noise. $\eta_{0.9}$: injected-noise level $\eta=\sigma_w^2/P$ at which the AUC falls below 0.9.}
\label{tab:ae_vs_c42}
\newcommand*{\aeb}[1]{{\bfseries\boldmath#1}}
\footnotesize
\begin{tabular}{@{}r cccc cccc@{}}
\toprule
 & \multicolumn{4}{c}{Cable} & \multicolumn{4}{c}{Radio link} \\
\cmidrule(lr){2-5}\cmidrule(lr){6-9}
 & \multicolumn{2}{c}{AUC (no noise)} & \multicolumn{2}{c}{$\eta_{0.9}$}
 & \multicolumn{2}{c}{AUC (no noise)} & \multicolumn{2}{c}{$\eta_{0.9}$} \\
\cmidrule(lr){2-3}\cmidrule(lr){4-5}\cmidrule(lr){6-7}\cmidrule(lr){8-9}
$M$ & AE & $C_{42}$ & AE & $C_{42}$ & AE & $C_{42}$ & AE & $C_{42}$ \\
\midrule
4    & $1.000$       & $1.000$ & \aeb{${>}10$}               & $9.8{\cdot}10^{-1}$
     & $1.000$       & $1.000$ & \aeb{${>}10$}               & $9.4{\cdot}10^{-1}$ \\
16   & \aeb{$1.000$} & $0.973$ & \aeb{$3.4{\cdot}10^{-2}$}   & $3.7{\cdot}10^{-3}$
     & \aeb{$1.000$} & $0.969$ & \aeb{$9.1{\cdot}10^{-3}$}   & $3.7{\cdot}10^{-3}$ \\
32   & \aeb{$1.000$} & $0.977$ & \aeb{$4.2{\cdot}10^{-2}$}   & $2.2{\cdot}10^{-2}$
     & \aeb{$1.000$} & $0.363$ & \aeb{$1.2{\cdot}10^{-2}$}   & ---                 \\
64   & \aeb{$1.000$} & $0.920$ & \aeb{$4.2{\cdot}10^{-2}$}   & $1.2{\cdot}10^{-3}$
     & \aeb{$1.000$} & $0.909$ & \aeb{$1.2{\cdot}10^{-2}$}   & ${<}10^{-3}$        \\
128  & \aeb{$1.000$} & $0.916$ & \aeb{$1.9{\cdot}10^{-1}$}   & ${<}10^{-3}$
     & \aeb{$1.000$} & $0.949$ & \aeb{$3.4{\cdot}10^{-2}$}   & $1.9{\cdot}10^{-3}$ \\
256  & \aeb{$1.000$} & $0.922$ & \aeb{$5.8{\cdot}10^{-2}$}   & $3.0{\cdot}10^{-3}$
     & \aeb{$0.993$} & $0.933$ & \aeb{$1.2{\cdot}10^{-2}$}   & $1.7{\cdot}10^{-3}$ \\
512  & \aeb{$1.000$} & $0.888$ & \aeb{$9.0{\cdot}10^{-3}$}   & ---
     & \aeb{$0.995$} & $0.906$ & \aeb{$3.8{\cdot}10^{-2}$}   & ${<}10^{-3}$        \\
1024 & \aeb{$1.000$} & $0.937$ & \aeb{$2.2{\cdot}10^{-2}$}   & $2.3{\cdot}10^{-3}$
     & \aeb{$1.000$} & $0.941$ & \aeb{$1.0{\cdot}10^{-1}$}   & $1.8{\cdot}10^{-3}$ \\
\bottomrule
\end{tabular}
\end{table*}
We consider the same conditions: both detectors operate on the same blocks of $16\,000$ IQ samples, collected over $8$~ms, i.e., one chunk $\mathbf{F}$ of $T = 16$ feature vectors computed on 1,000 IQ samples each, and the injected noise has the same realizations for both. Hence, both detectors observe the same $3\,200$ payload samples per decision, diluted by the same preamble, and neither exploits the frame timing (Sect.~\ref{sec:statistical_analysis}). The $C_{42}$ detector scores each block through the distance $d$ of its statistic from the reference mean $\mu_{M_R}(\theta_0)$, whereas the AE uses the reconstruction error $e(\mathbf{F})$. We report two metrics for each order: (i) the one-vs-all AUC without injected noise, which measures the detection capability in nominal conditions, and (ii) the noise level $\eta_{0.9}$ at which the AUC first falls below $0.9$, which measures the robustness against the SNR mismatch. 
Without injected noise, the AE achieves an AUC of $1.000$ for every order over the RF cable and for six out of eight orders over the wireless link, the minimum being $0.993$ (256-QAM). The $C_{42}$ detector achieves the same performance only for 4-QAM. The advantage of the AE is even more evident in the presence of noise, since its $\eta_{0.9}$ exceeds that of $C_{42}$ for every order and in both configurations. For 4-QAM, the AUC of the AE never falls below $0.9$ in the explored range ($\eta \le 10$), whereas that of $C_{42}$ falls below $0.9$ at $\eta \approx 0.98$ (RF cable) and $0.94$ (wireless). For the orders $M \ge 16$, the AE tolerates noise levels between $9.0 \cdot 10^{-3}$ and $1.9 \cdot 10^{-1}$ over the RF cable, and between $9.1 \cdot 10^{-3}$ and $1.0 \cdot 10^{-1}$ over the wireless link, whereas $C_{42}$ breaks down at $\eta \le 2.2 \cdot 10^{-2}$ and $\eta \le 3.7 \cdot 10^{-3}$, respectively. Overall, the AE matches the $C_{42}$ for 4-QAM without noise and outperforms it in all other cases, both in terms of detection under nominal conditions and robustness to injected noise. Finally, two entries are undefined and marked with a dash in Table~\ref{tab:ae_vs_c42}, i.e., $\eta_{0.9}$ of the $C_{42}$ detector for 512-QAM over the RF cable and for 32-QAM over the wireless link. Indeed, the corresponding AUC is already below $0.9$ without injected noise ($0.888$ and $0.363$, respectively).

\begin{finding}
Our analysis demonstrates that the AE-based classifier identifies all the QAM orders up to 1024-QAM, in both the RF-cable and wireless scenarios, from observations of only $8$~ms ($16\,000$ IQ samples), without any knowledge of the OOD classes, with an AUC of at least $0.993$ in nominal conditions. On the same samples, the AE outperforms the $C_{42}$ statistic for every order $M \ge 16$, both in nominal conditions and with injected noise.
\end{finding}

\subsection{Observation Window and Sample Budget}
\label{sec:required_iq_samples}
For a blind observer, the number of IQ samples required by a decision corresponds to the minimum time for which the transmission must be observed. Unlike a legitimate receiver, the observer controls neither the duration nor the timing of the transmission. Thus, bursty transmissions, frequency-hopping schemes, and links operating under \ac{AMC}, whose modulation order may change at every scheduling interval~\cite{3gpp38214}, offer only short windows over which the modulation is stationary. Moreover, a blind observer might need to assess multiple transmitters, so shorter observations translate into more transmitters being classified in real time. In this section, we investigate how far the number of chunks and IQ samples can be reduced and how the observer should split between the number of IQ samples per feature vector $n$ and the number $T$ of feature vectors per chunk. We recall that both quantities derive from the processing chain of Sect.~\ref{sec:feature_extraction}. Therefore, each decision covers $N = nT$ contiguous IQ samples, i.e., $nT/F_s$ seconds of signal. For every pair $(n, T)$, we trained a dedicated AE on the training split of the reference modulation order, so the AE always processes feature vectors and sequences of the size it has been trained for.

{\bf Lower bound on the observation.} The frame structure of Sect.~\ref{sec:scenario} sets a lower bound on the number of samples on which we can base an inference on the modulation order. Since the observer is not synchronized, a decision covers $N$ contiguous samples at an arbitrary position with respect to the frames of $F = 2\,000$ samples. Of the $250$ symbols of each frame, only the $50$ payload symbols, i.e., the $5$ counter symbols and the $45$ random symbols, are modulated with the order $M$, whereas the remaining $250 - 45 - 5 = 200$ symbols form the QPSK preamble, identical for every order. Hence, $N_0 = 200L = 1\,600$ consecutive samples of each frame carry no information on the order, and a window of $N \le N_0$ samples might contain no payload, thus carrying no information on the order. Therefore, only the windows longer than the preamble are guaranteed to contain payload samples. Accordingly, we adopt $N_{\min} = N_0 = 1\,600$ samples ($0.8$\,ms) as the lower bound of the observation for the test frames of this work. The bound is a peculiarity of these frames, whose header is four times as long as the payload, and it scales with the header duration; therefore, our setting is conservative, since practical standards employ payloads much longer than the header. 

\begin{figure*}[t]
 \centering
 \setlength{\tabcolsep}{6pt}
 \begin{tabular}{@{}cc@{}}
  \includegraphics[height=0.30\textwidth, clip, trim = 33 247 68 281]{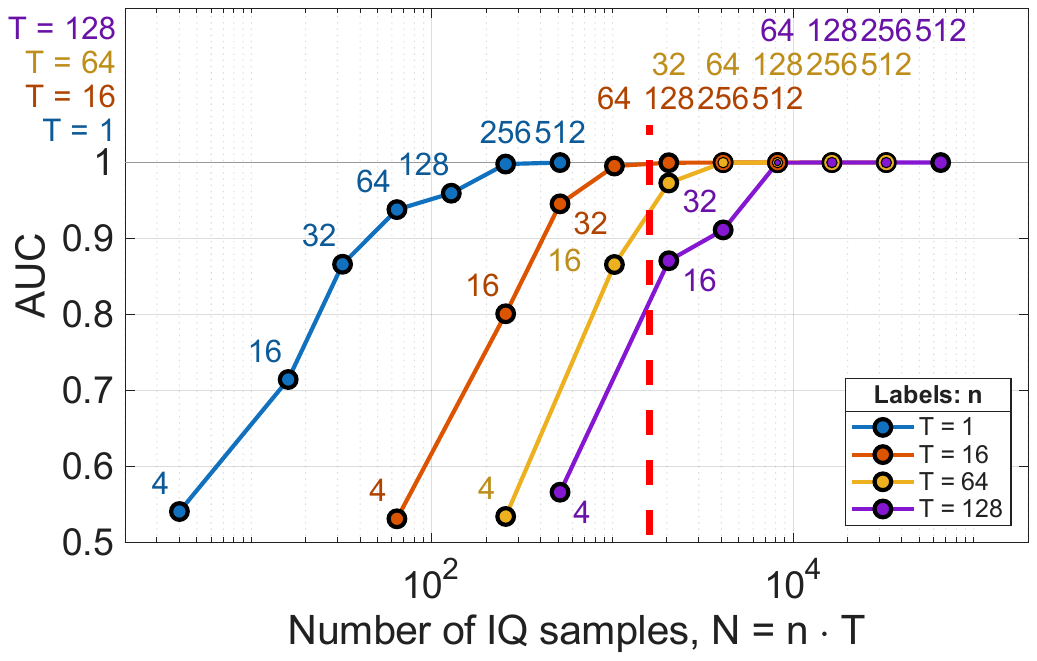} &
  \includegraphics[height=0.30\textwidth, clip, trim = 33 247 68 281]{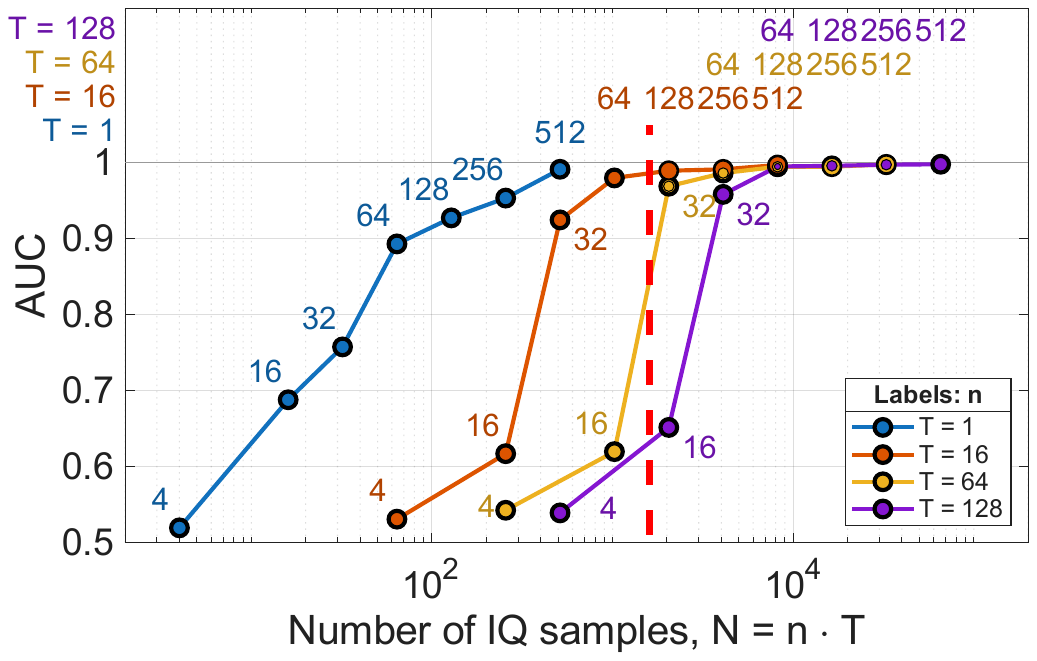} \\
  {\footnotesize (a)} & {\footnotesize (b)} \\
 \end{tabular}
 \caption{AE-based classifier: one-vs-all AUC versus the number of IQ samples $N = nT$ for the reference order $M_R = 1024$ without injected noise, for $T \in \{1, 16, 64, 128\}$ feature vectors; point labels: number $n$ of IQ samples per feature vector. (a) RF-cable and (b) wireless configuration. The vertical dashed line represents $N_{\min} = 1\,600$.}
 \label{fig:auc_N_1024QAM}
\end{figure*}

Figure~\ref{fig:auc_N_1024QAM} reports the one-vs-all AUC of the AE-based classifier as a function of the number of IQ samples $N$, for the reference order $M_R = 1024$ without injected noise, in (a) the RF-cable and (b) the wireless configuration, considering $T \in \{1, 16, 64, 128\}$ feature vectors and $n$ IQ samples per feature vector spanning between $4$ and $512$. All the other settings follow Sect.~\ref{sec:feature_extraction}. In both configurations and for every $T$, the AUC increases with $n$, from values between $0.52$ and $0.57$ at $n = 4$, i.e., close to a random guess, up to about $1$. The points with $N < N_{\min}$ lie in the region where a large fraction of the window contains only preamble samples: this does not prevent the classifier from guessing the order, but the confidence of the result is affected.

The wireless configuration (Fig.~\ref{fig:auc_N_1024QAM}(b)) exhibits the same qualitative behavior, but requires longer observations. Above $N_{\min}$, the AUC exceeds $0.99$ from $N = 2\,048$ samples, attained with $(n, T) = (128, 16)$. We attribute this gap to the propagation conditions of the wireless link, where the additional link loss of about $17.6$\,dB at unchanged receiver gain lowers the \ac{SNR}, and the furnished office introduces multipath propagation. Both effects spread the received samples around the ideal constellation points. Thus, the statistics computed on a block of $n$ samples exhibit a larger variance, and more samples are needed before each feature vector reproduces the global description of the modulation learned by the AE. Nonetheless, in both configurations, the smallest budget above $N_{\min}$ is one frame period, i.e., $N = 2\,000$ samples ($1$\,ms), eight times shorter than the setting adopted so far ($n = 10^{3}$, $T = 16$), which is therefore conservative in both configurations.
Therefore, the number of IQ samples required by the AE is not driven by the density of the constellation. This is in contrast with cumulant-based statistics, whose convergence toward a common limit as $M$ grows calls for longer observations for denser constellations~\cite{swami2000}. The curves also show that $n$ and $T$ are not interchangeable. For a given $N$, increasing the number of IQ samples per feature vector ($n$) is considerably more effective than allocating them to the number of feature vectors ($T$). For instance, for $N = 2\,048$, above $N_{\min}$, the AUC is $1.000$, $0.975$, and $0.87$ over the RF cable, and $0.99$, $0.97$, and $0.65$ over the wireless link, with $(n, T) = (128, 16)$, $(32, 64)$, and $(16, 128)$, respectively. The reason lies in the features: percentiles, extrema, kurtosis, and cumulants are meant to describe the amplitude distribution of the received signal, i.e., a global property of the modulation, which emerges only when the observed samples span a sufficiently large and diverse set of symbols. Instead, a small $n$ captures only a local portion of the IQ sequence. Since $L = 8$, a block of $n = 4$ samples captures half a symbol and, considering the case of $n = 64$, it collects only eight symbols, so its statistics reflect few symbols from the whole constellation, rather than the constellation as a whole. Moreover, in the test frames, a fraction $p(n)$ of the feature vectors, e.g., $0.77$ for $n = 64$, contains only preamble samples and adds to the average error a term that is the same for every order. Such local descriptions are intrinsically inconsistent with the global pattern that distinguishes one order from another. Increasing $T$ only partially compensates for this limitation: each of the $T$ feature vectors is still computed on a local portion of the sequence, so averaging their reconstruction errors reduces the fluctuations of the score but cannot recover a global pattern that none of the vectors captures. Conversely, increasing $n$ brings each feature vector closer to the global description of the signal. 

In summary, for a blind observer, $n$ and $T$ govern a trade-off between observation time and stability of the decision. A single vector ($T = 1$) minimizes the inference cost of the AE and, provided that $n \ge N_{\min}$, the observation time. Therefore, it is preferable against short bursts, hopping schemes, and frequent modulation transitions, and when many emitters must be scanned. A larger $T$ averages the reconstruction errors across $T$ distinct vectors, reducing fluctuations in the score induced by time-varying impairments, but requires the modulation to remain unchanged over a longer window. The configuration adopted in this work favors the latter aspect, whereas an observer constrained by the observation time can reduce the budget by a factor of eight, down to one frame period ($1$\,ms), i.e., just above the lower bound $N_{\min}$, while keeping the AUC at about $0.99$ in both configurations. With longer payloads of real-world communication standards, the bound, and hence the minimum observation, is likely higher.

\begin{finding} Our analysis demonstrates that blind modulation recognition is possible even in the conservative assumption of frames whose payload is only one-fourth as long as the header. Under this assumption, one frame period, i.e., $2\,000$ IQ samples ($1$\,ms), is enough to recognize a 1024-QAM modulation with an AUC of $0.99$ in both the RF-cable and wireless configurations. 
\end{finding}

\section{Open-Set Recognition in a Real Environment}
\label{sec:open_set_recognition}

The previous sections characterize the recognition of one reference order at a time, over the RF cable and over a $2$\,m LoS link within a single room. In this section, we assess our solution in a real office environment, i.e., the NLoS configuration introduced in Sect.~\ref{sec:scenario}, and compare it with a state of the art of open-set \ac{AMR} technique, represented by the solution by Chen et al. in~\cite{Chen2023}.

\begin{figure}
 \centering
 \includegraphics[width=0.8\columnwidth, angle = 0,trim = 0mm 0mm 0mm 0mm]{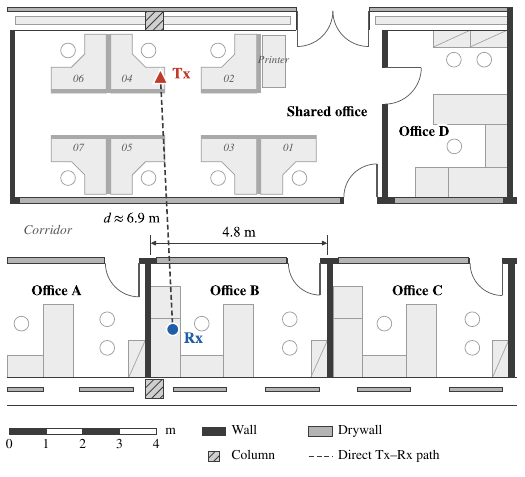}
 \caption{Floor plan of the office environment: the transmitter (Tx) and the receiver (Rx) are in two separate offices, about $6.9$\,m apart, and the direct path between them is obstructed.}
 \label{fig:floorplan}
\end{figure}

{\bf Measurement scenario.} Figure~\ref{fig:floorplan} depicts our considered office environment. We placed the transmitter at a desk in a shared office, and the receiver in a separate office across the corridor, at a distance of approx. $6.9$\,m. The direct path crosses the desks of the shared office, its wall, the corridor, and the drywall of the receiver's office. Thus, the link operates under non-line-of-sight (NLoS) conditions and is affected by the attenuation of each obstacle and by multipath propagation induced by walls and furniture. We use the same hardware, software, and acquisition procedure as described in Sect.~\ref{sec:scenario}.

{\bf Baseline.} We compare our solution to the open-set AMR scheme proposed in~\cite{Chen2023}. Among the various works on AMR (see Sect.~\ref{sec:related_work}), the selected baseline addresses a problem closest to ours with a fully specified architecture and evaluation protocol. The scheme relies on deep representation learning, with a model trained with a triplet loss to map the received signals to a feature space where the known modulations form distinct clusters. It models the distances between the training samples and the center of their cluster through extreme value theory (EVT), which provides the degree of membership of a test sample to each known class. It uses a set of binary classifiers to assign each sample to a known class or reject it as unknown. Moreover, the scheme is evaluated on a public dataset in terms of balanced accuracy versus openness. Like the rest of the literature on open-set \ac{AMR}, the scheme in~\cite{Chen2023} treats \ac{OSR} as a generic classification problem and it does not consider a blind observer, i.e., an eavesdropper that has no prior knowledge of the link and no control over the emitter, and must decide from short observations of signals (Sect.~\ref{sec:adversary_model}). Nevertheless, it provides a relevant reference for comparison, as it addresses \ac{OSR} in the context of \ac{AMR}. We re-implemented the scheme of~\cite{Chen2023} in MATLAB and applied it to the data and modulation orders of our solution.

{\bf Evaluation methodology.} The previous sections adopt a one-vs-all methodology: a single \ac{AE} is trained on the reference order $M_R$ and tested against the orders in $\mathcal{M} \setminus \{M_R\}$, pooled into a single \ac{OOD} class, so the outcome is a binary decision, assessed through the threshold-independent \ac{AUC}. 
Following the \ac{OSR} protocol of~\cite{Chen2023}, we now consider a bank of \acp{AE}, one for each known order. Let $\mathcal{M}_{\mathrm{K}} \subset \mathcal{M}$ be the set of the $K = |\mathcal{M}_{\mathrm{K}}|$ known orders, i.e., the orders observed during training, and let $\mathcal{M}_{\mathrm{U}} = \mathcal{M} \setminus \mathcal{M}_{\mathrm{K}}$ be the set of the remaining $|\mathcal{M}_{\mathrm{U}}| = |\mathcal{M}| - K$ orders, which are unknown. We train each AE of the bank only on the chunks of its order, as in Sect.~\ref{sec:feature_extraction}, and test the bank against the chunks of all the orders in $\mathcal{M}$. As in Sect.~\ref{sec:feature_extraction}, we take each decision on a chunk of $16\,000$ IQ samples, well above the lower bound $N_{\min}$ of Sect.~\ref{sec:required_iq_samples}. Each chunk is processed by all the \acp{AE} of the bank and is assigned to the known order whose \ac{AE} yields the lowest reconstruction error, provided that this error does not exceed the acceptance threshold of that \ac{AE}. Otherwise, we label the chunk as unknown. The decision is thus $(K+1)$-ary: the bank must both identify the order of the chunks of known orders and reject those of unknown orders. For $K = 7$, we evaluate all the $\binom{|\mathcal{M}|}{7} = 8$ sets of known orders and, for each $K \in \{2, \dots, 6\}$, three sets drawn at random among the $\binom{|\mathcal{M}|}{K}$ possible ones.

{\bf Openness.} The difficulty of an OSR task increases with the fraction of classes that are not observed during training, which is quantified through the openness~\cite{Scheirer2013}. For a task with $C_{\mathrm{tr}}$ classes observed during training and $C_{\mathrm{te}}$ classes presented at test time, the openness is commonly defined as in Eq.~\ref{eq:openness}:
\begin{equation}
O = 1 - \sqrt{\frac{2\,C_{\mathrm{tr}}}{C_{\mathrm{tr}} + C_{\mathrm{te}}}}.
\label{eq:openness}
\end{equation}
In our setting, $C_{\mathrm{tr}} = K$ and $C_{\mathrm{te}} = |\mathcal{M}| = 8$, since the test chunks span all the orders. Thus, $O = 1 - \sqrt{2K/(K+|\mathcal{M}|)}$. For $K = |\mathcal{M}|$, i.e., $\mathcal{M}_{\mathrm{K}} = \mathcal{M}$, the argument of the square root is $16/16 = 1$ and $O = 0$, i.e., the problem is closed-set (not considered in this work). As $K$ decreases, the openness increases: for $K = 7$, $2K/(K+|\mathcal{M}|) = 14/15$ and $O = 1 - 0.966 \approx 0.03$, whereas for $K = 2$, $2K/(K+|\mathcal{M}|) = 4/10$ and $O = 1 - 0.632 \approx 0.37$. The one-vs-all methodology of the previous sections corresponds to $\mathcal{M}_{\mathrm{K}} = \{M_R\}$, i.e., to $K = 1$ and $O = 1 - \sqrt{2/9} \approx 0.53$, which is the largest openness attainable with $|\mathcal{M}| = 8$ orders, for which the bank reduces to a single AE and the decision to a binary one.

{\bf Accuracy and balanced accuracy.} The bank of \acp{AE} assigns each test chunk a label $\hat{y} \in \mathcal{M}_{\mathrm{K}} \cup \{u\}$, where $u$ denotes an unknown order. The true (positive) label is $y = M$ for a chunk of order $M \in \mathcal{M}_{\mathrm{K}}$, and $y = u$ for a chunk of any order in $\mathcal{M}_{\mathrm{U}}$. The accuracy is the fraction of correctly labeled chunks, 
as per Eq.~\ref{eq:acc}:
\begin{equation}
\mathrm{Acc} = \frac{\sum_{M \in \mathcal{M}_{\mathrm{K}}} C_M + C_u}{\sum_{M \in \mathcal{M}_{\mathrm{K}}} N_M + N_u},
\label{eq:acc}
\end{equation}
where $C_M$ and $N_M$ are the numbers of correctly labeled and total chunks of order $M$, and $C_u$, $N_u$ are those of the unknown orders.
In contrast, the balanced accuracy does not take into account the order to which a chunk is assigned, but only whether the chunk is recognized as belonging to the pool of the known orders. Let $r_{\mathrm{K}}$ be the fraction of chunks of orders in $\mathcal{M}_{\mathrm{K}}$ that are assigned to any known order, irrespective of whether it is their own, and let $r_u$ be the fraction of chunks of orders in $\mathcal{M}_{\mathrm{U}}$ that are labeled as unknown. The balanced accuracy is defined as per Eq.~\ref{eq:bacc}:
\begin{equation}
\mathrm{BAcc} = \frac{r_{\mathrm{K}} + r_u}{2}.
\label{eq:bacc}
\end{equation}
Note that, unlike the accuracy, the balanced accuracy weighs the known and the unknown pools equally, regardless of their sizes, which vary with $K$. Since the balanced accuracy is the metric adopted in~\cite{Chen2023}, we report both metrics.

\begin{figure*}[t]
 \centering
 \setlength{\tabcolsep}{6pt}
 \begin{tabular}{@{}cc@{}}
  \includegraphics[height=0.30\textwidth, clip, trim = 42 251 68 270]{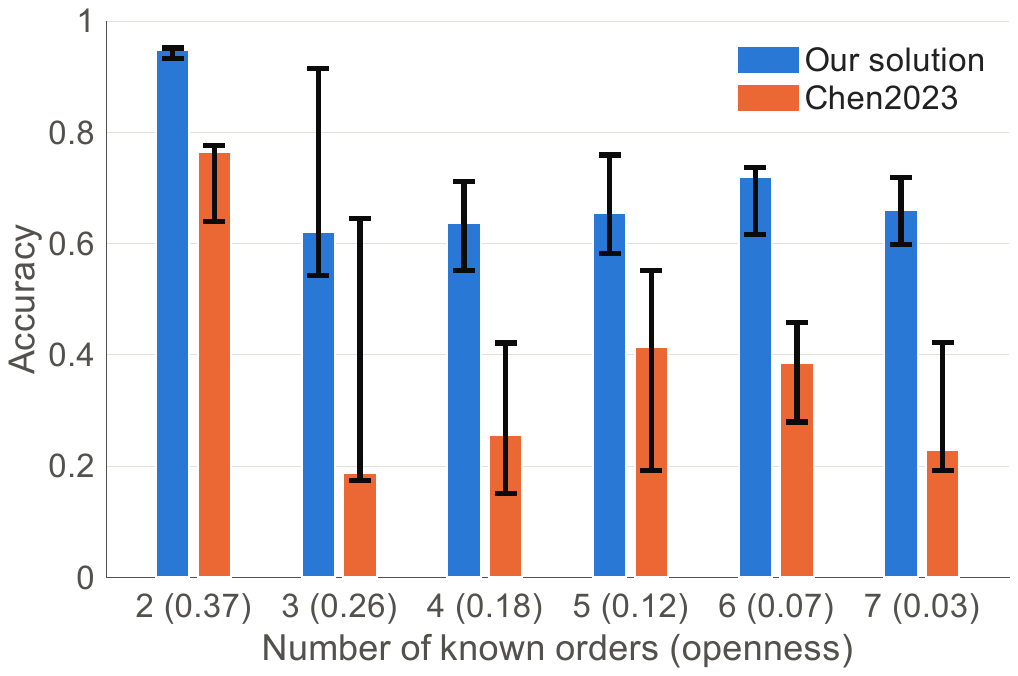} &
  \includegraphics[height=0.30\textwidth, clip, trim = 42 251 68 270]{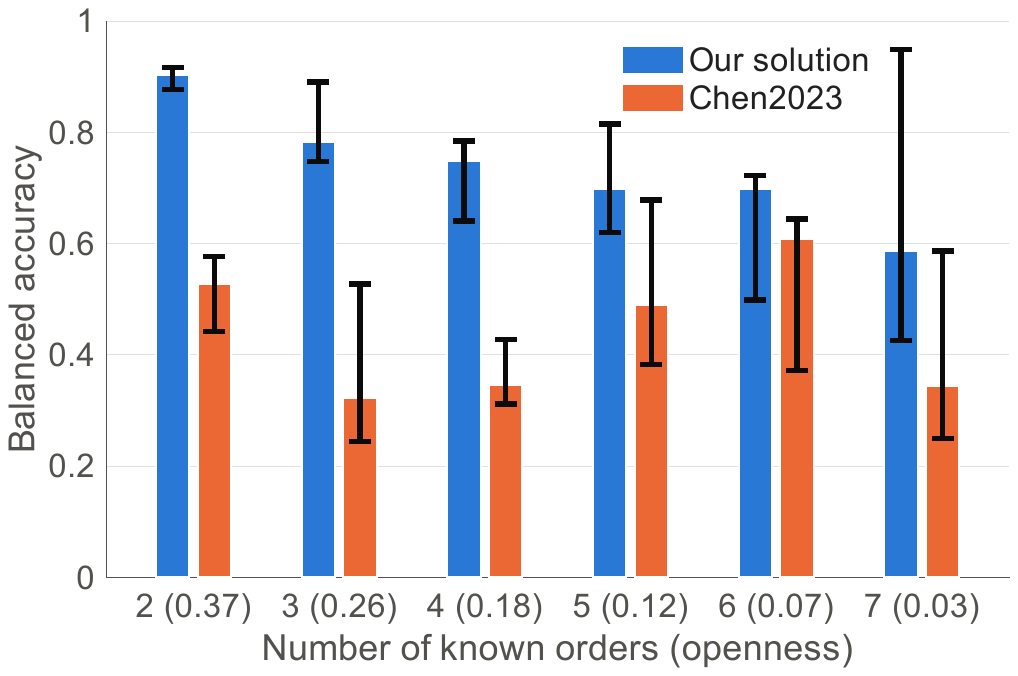} \\
  {\footnotesize (a)} & {\footnotesize (b)} \\
 \end{tabular}
 \caption{Open-set recognition in the office environment of Fig.~\ref{fig:floorplan}: (a) accuracy and (b) balanced accuracy of our solution and of~\cite{Chen2023} versus the number $K$ of known orders, with the corresponding openness $O$ in parentheses. Bars represent the median over the sets of known orders and whiskers the range (minimum to maximum) over the same sets.}
 \label{fig:osr_radio_office_blockRMS_openness}
\end{figure*}

{\bf Results.} Figure~\ref{fig:osr_radio_office_blockRMS_openness} reports (a) the accuracy and (b) the balanced accuracy of our solution and of~\cite{Chen2023}, as a function of the number $K$ of known modulation orders, together with the corresponding openness. Each bar reports the median across sets of known orders, and its whiskers span from the minimum to the maximum across the sets. Our solution outperforms~\cite{Chen2023} for every $K$ and for both metrics. However, we note that the accuracy alone can be misleading at high openness. For $K = 2$, the accuracy of~\cite{Chen2023} is close to the value $0.75$, and for $K = 3$ ours is close to the corresponding value $0.625$. The balanced accuracy resolves this ambiguity. 
For $K = 2$, the balanced accuracy of~\cite{Chen2023} is $0.53$, i.e., barely above the random guess, whereas for $K = 3$ ours is $0.78$. Indeed, our solution separates known from unknown orders rather than accepting or rejecting chunks indiscriminately. We attribute the decrease of our balanced accuracy with $K$ to the rejection of the unknown orders. As $K$ increases, $\mathcal{M}_{\mathrm{U}}$ shrinks to a few orders, each of which is more likely to lie between two known orders with similar constellations. Therefore, its chunks might be accepted by the AE of a neighboring order, contributing to a lower $r_u$. 

\section{Related Work}
\label{sec:related_work}

The current state of the art in \ac{AMR} can be categorized into various research directions, as discussed below.

{\bf Likelihood- and feature-based \ac{AMR}.} Likelihood-based classifiers formulate \ac{AMR} as a multiple-hypothesis test, aiming at minimizing the probability of misclassification when the signal model is fully specified~\cite{wei2000ml, hameed2009likelihood}. Their performance depends on nuisance parameters, including carrier phase and frequency, timing, and \ac{SNR}, whose estimation or marginalization becomes increasingly costly for large candidate constellations~\cite{dobre2007survey}. Feature-based methods trade optimality for robustness and lower complexity. The normalized fourth-order cumulants proposed by~\cite{swami2000}, invariant to carrier phase and amplitude scaling, distinguish low-order constellations at moderate \ac{SNR} and motivate our $C_{42}$ baseline (Sect.~\ref{sec:statistical_analysis}). High-order \ac{QAM} has been addressed using higher-order cumulants and hierarchical polynomial classifiers~\cite{abdelmutalab2016hpc}, logarithmic decision thresholds for constellations up to 1024-\ac{QAM}~\cite{ali2019mqam}, and graph-based analysis up to 256-\ac{QAM}~\cite{yan2019graph}. These methods are all evaluated on simulated AWGN and fading channels. Over-the-air recordings have instead been considered in~\cite{yalcinkaya2024hossvm}, which applies a hierarchical SVM to seventeen analog and digital modulation schemes. However, none of these works analyzes how unknown \ac{SNR}-induced statistical shifts compare with the inter-class separation of dense constellations on real hardware, as investigated in Sect.~\ref{sec:statistical_analysis}.

{\bf \ac{DL}-based \ac{AMR}.} \ac{DL} approaches for \ac{AMR} consider \acp{CNN} operating on raw IQ samples~\cite{meng2018amc,oshea2016cnn,oshea2018ota}, recurrent networks processing amplitude and phase~\cite{rajendran2018distributed}, and image-based classifiers using constellation diagrams~\cite{peng2019constellation}, as surveyed in~\cite{huynhthe2021survey,zhou2020survey,liu2022representation}. More recent architectures address dense constellations through convolutional attention mechanisms~\cite{zhang2023hocan}, generative adversarial networks for low-SNR operation~\cite{zha2023gan}, and CNN--Mamba networks for long sequences~\cite{zhu2025convmamba}. These methods rely on supervised closed-set classification, requiring labeled training samples for every test class. Their evaluation commonly uses simulated signals or RadioML, whose highest modulation order is 256-QAM and whose frames contain 128~\cite{oshea2016cnn} or 1024~\cite{oshea2018ota} samples. The dataset Sig53~\cite{boegner2022sig53} extends the modulation orders to 512- and 1024-QAM, but includes signals from ideal constellations with simulated impairments. Thus, results obtained on this dataset, including those in~\cite{zhu2025convmamba}, do not capture the impairments of real radio hardware and communication links. DetectNet~\cite{gao2019dlss} applies \ac{DL} to spectrum sensing and only decides whether a primary user is present in synthetic signals of order up to 64-QAM, without recognizing the modulation order.

{\bf High-order QAM on real hardware.} Real-world \ac{SDR}-based testbeds employ QAM constellations up to 256 points in multi-antenna prototypes~\cite{lu2017mimosdr}, mmWave transceivers~\cite{liu2023mmwave}, directional links~\cite{dirqam}, adaptive modems~\cite{adaptqam}, and channel-coding evaluations~\cite{alashqar2023coding}. These studies assess link performance at an intended receiver aware of the modulation order. The closest work to ours is~\cite{kim2024ofdm}, which classifies Wi-Fi~6 and 5G~NR downlink signals (i.e., including 256- and 1024-QAM) using synthetic and over-the-air captures. However, it does not identify or classify the modulation order. It estimates OFDM numerology from the cyclic prefix and feeds phase, through a supervised closed-set CNN. Unlike them, the observer in our work does not rely on waveform-specific structure and performs open-set recognition of 32-, 128-, and 512-QAM cross constellations. Distributed sensors and crowdsourced infrastructures such as Electrosense further demonstrate the feasibility of passive monitoring with commodity hardware~\cite{rajendran2018distributed,rajendran2018electrosense}.

{\bf Open-set recognition.} \ac{OSR} addresses classification problems in which test samples may belong to classes absent during training. The problem and the openness measure were introduced in~\cite{Scheirer2013}, while~\cite{bendale2016openmax} extended DL classifiers through EVT-based activation recalibration. A comprehensive review is provided in~\cite{geng2021osrsurvey}. In \ac{AMR}, generalized end-to-end learning is used in~\cite{zhang2022ge2e}, while~\cite{gong2022multitask} combines multi-task learning, a counterfactual generative adversarial network, and EVT for unknown-signal detection. The scheme in~\cite{Chen2023} uses triplet-loss learning to form clusters of known modulations and EVT-based binary classifiers to reject unknown signals. Other approaches rely on \acp{AE}, e.g.,~\cite{zhang2025cir} conditions reconstruction on known classes, whereas~\cite{rajendran2019saife} detects spectrum anomalies without identifying the modulation. These methods generally train a single model on labeled examples from multiple known classes and do not address the constraints of a blind observer operating on short signal observations (Sect.~\ref{sec:adversary_model}). Instead, our approach trains one \ac{AE} per modulation order using samples solely from that order. We compared it to~\cite{Chen2023} in Sect.~\ref{sec:open_set_recognition}.

{\bf Waveform recognition in attacks.} Several wireless attacks assume prior knowledge of the victim's waveform. Reactive jammers disrupt detected transmissions~\cite{wilhelm2011reactive}, commodity Wi-Fi devices enable selective jamming and man-in-the-middle attacks~\cite{vanhoef2014wifi}, and LTE networks are vulnerable to attacks targeting specific physical channels~\cite{lichtman2016lte}. Jamming effectiveness also depends on the victim's modulation scheme~\cite{amuru2015optimal}, as reviewed in~\cite{pirayesh2022jamming}. These attacks assume that the waveform is known or can be obtained by decoding a known protocol, whereas we investigate its blind inference. Other studies use adversarial perturbations to mislead \ac{AMR} classifiers~\cite{sadeghi2019adversarial} or conceal transmissions from eavesdroppers~\cite{flowers2020evasion}. Finally, \ac{AMR} complements \ac{RFF} literature~\cite{brik2008radiometric,danev2012physical}, whose stability~\cite{irfan_shifting_2025}, carrier-frequency dependence~\cite{huso_frequency_2025}, and application to satellite links~\cite{oligeri_satprint_2024} have recently been investigated. The two tasks distinguish, respectively, how a device transmits and which device is transmitting.

\section{Conclusion}
\label{sec:conclusion}

In this paper, we investigated \ac{AMR} as the reconnaissance phase of an attack, from the viewpoint of a blind observer that cannot decode the transmission and has no knowledge of the modulations it has not observed. On measurements of eight \ac{QAM} orders, up to 1024-\ac{QAM}, over cable, LoS, and NLoS links, the statistical cumulant $C_{42}$ cannot separate the orders $M \ge 16$, whereas an \ac{AE} trained on a single order and fed with block statistics of the raw \ac{IQ} samples recognizes every order with an AUC of at least $0.993$ from $8$\,ms of signal. Organized as a bank of \acp{AE}, the same approach outperforms the state of the art in a real scenario (i.e., office environment). Since the payload of our test frames is four times shorter than their header, these results are conservative. Hence, the modulation order of a link leaks to a passive observer within about one millisecond, regardless of headers, encryption, and proprietary signaling, and threat models for wireless systems should account for this leakage.

\newpage
\bibliographystyle{ACM-Reference-Format}
\balance
\bibliography{main}

@book{azzouz1996amr,
  author    = {Azzouz, Elsayed E. and Nandi, Asoke K.},
  title     = {Automatic Modulation Recognition of Communication Signals},
  publisher = {Kluwer Academic Publishers},
  address   = {Boston, MA, USA},
  year      = {1996}
}

@article{dobre2007survey,
  author  = {Dobre, Octavia A. and Abdi, Ali and Bar-Ness, Yeheskel and Su, Wei},
  title   = {Survey of automatic modulation classification techniques: classical approaches and new trends},
  journal = {IET Communications},
  volume  = {1},
  number  = {2},
  pages   = {137--156},
  month   = apr,
  year    = {2007},
  doi     = {10.1049/iet-com:20050176}
}

@article{wei2000ml,
  author  = {Wei, Wen and Mendel, Jerry M.},
  title   = {Maximum-likelihood classification for digital amplitude-phase modulations},
  journal = {IEEE Transactions on Communications},
  volume  = {48},
  number  = {2},
  pages   = {189--193},
  month   = feb,
  year    = {2000}
}

@article{hameed2009likelihood,
  author  = {Hameed, Fahed and Dobre, Octavia A. and Popescu, Dimitrie C.},
  title   = {On the likelihood-based approach to modulation classification},
  journal = {IEEE Transactions on Wireless Communications},
  volume  = {8},
  number  = {12},
  pages   = {5884--5892},
  month   = dec,
  year    = {2009}
}

@inproceedings{oshea2016cnn,
  author    = {O'Shea, Timothy J. and Corgan, Johnathan and Clancy, T. Charles},
  title     = {Convolutional radio modulation recognition networks},
  booktitle = {Proc. Int. Conf. on Engineering Applications of Neural Networks (EANN)},
  address   = {Aberdeen, UK},
  pages     = {213--226},
  month     = sep,
  year      = {2016}
}

@article{oshea2018ota,
  author  = {O'Shea, Timothy J. and Roy, Tamoghna and Clancy, T. Charles},
  title   = {Over-the-air deep learning based radio signal classification},
  journal = {IEEE Journal of Selected Topics in Signal Processing},
  volume  = {12},
  number  = {1},
  pages   = {168--179},
  month   = feb,
  year    = {2018},
  doi     = {10.1109/JSTSP.2018.2797022}
}

@article{meng2018amc,
  author  = {Meng, Fan and Chen, Peng and Wu, Lenan and Wang, Xianbin},
  title   = {Automatic modulation classification: A deep learning enabled approach},
  journal = {IEEE Transactions on Vehicular Technology},
  volume  = {67},
  number  = {11},
  pages   = {10760--10772},
  month   = nov,
  year    = {2018}
}

@article{peng2019constellation,
  author  = {Peng, Shengliang and Jiang, Hanyu and Wang, Huaxia and Alwageed, Hathal and Zhou, Yu and Sebdani, Marjan Mazrouei and Yao, Yu-Dong},
  title   = {Modulation classification based on signal constellation diagrams and deep learning},
  journal = {IEEE Transactions on Neural Networks and Learning Systems},
  volume  = {30},
  number  = {3},
  pages   = {718--727},
  month   = mar,
  year    = {2019}
}

@article{haykin2005cr,
  author  = {Haykin, Simon},
  title   = {Cognitive radio: Brain-empowered wireless communications},
  journal = {IEEE Journal on Selected Areas in Communications},
  volume  = {23},
  number  = {2},
  pages   = {201--220},
  month   = feb,
  year    = {2005}
}

@article{rajendran2018distributed,
  author  = {Rajendran, Sreeraj and Meert, Wannes and Giustiniano, Domenico and Lenders, Vincent and Pollin, Sofie},
  title   = {Deep learning models for wireless signal classification with distributed low-cost spectrum sensors},
  journal = {IEEE Transactions on Cognitive Communications and Networking},
  volume  = {4},
  number  = {3},
  pages   = {433--445},
  month   = sep,
  year    = {2018}
}

@article{rajendran2018electrosense,
  author  = {Rajendran, Sreeraj and Calvo-Palomino, Roberto and Fuchs, Markus and Van den Bergh, Bertold and Cordob{\'e}s, H{\'e}ctor and Giustiniano, Domenico and Pollin, Sofie and Lenders, Vincent},
  title   = {Electrosense: Open and big spectrum data},
  journal = {IEEE Communications Magazine},
  volume  = {56},
  number  = {1},
  pages   = {210--217},
  month   = jan,
  year    = {2018}
}

@article{zhou2020survey,
  author  = {Zhou, Ruolin and Liu, Fugang and Gravelle, Christopher W.},
  title   = {Deep learning for modulation recognition: A survey with a demonstration},
  journal = {IEEE Access},
  volume  = {8},
  pages   = {67366--67376},
  year    = {2020}
}

@article{huynhthe2021survey,
  author  = {Huynh-The, Thien and Pham, Quoc-Viet and Nguyen, Toan-Van and Nguyen, Thanh Thi and Ruby, Rukhsana and Zeng, Ming and Kim, Dong-Seong},
  title   = {Automatic modulation classification: A deep architecture survey},
  journal = {IEEE Access},
  volume  = {9},
  pages   = {142950--142971},
  year    = {2021}
}

@misc{darpa2017rfmls,
  author       = {{Defense Advanced Research Projects Agency (DARPA)}},
  title        = {Radio Frequency Machine Learning Systems ({RFMLS})},
  howpublished = {\url{https://www.darpa.mil/research/programs/radio-frequency-machine-learning-systems}},
  year         = {2017},
  note         = {Program announcement, Aug. 2017. Accessed: Sep. 10, 2026}
}

@article{sadeghi2019adversarial,
  author  = {Sadeghi, Meysam and Larsson, Erik G.},
  title   = {Adversarial attacks on deep-learning based radio signal classification},
  journal = {IEEE Wireless Communications Letters},
  volume  = {8},
  number  = {1},
  pages   = {213--216},
  month   = feb,
  year    = {2019}
}

@article{flowers2020evasion,
  author  = {Flowers, Bryse and Buehrer, R. Michael and Headley, William C.},
  title   = {Evaluating adversarial evasion attacks in the context of wireless communications},
  journal = {IEEE Transactions on Information Forensics and Security},
  volume  = {15},
  pages   = {1102--1113},
  year    = {2020}
}

@techreport{3gpp38214,
  author      = {{3GPP}},
  title       = {{NR}; Physical layer procedures for data},
  institution = {3rd Generation Partnership Project (3GPP)},
  type        = {Technical Specification (TS)},
  number      = {38.214},
  note = {Release 17},
  year        = {2022}
}

@misc{ieee80211ax,
  author       = {{IEEE}},
  title        = {{IEEE} Standard for Information Technology---Telecommunications and Information Exchange between Systems Local and Metropolitan Area Networks---Specific Requirements Part 11: Wireless {LAN} Medium Access Control ({MAC}) and Physical Layer ({PHY}) Specifications Amendment 1: Enhancements for High-Efficiency {WLAN}},
  howpublished = {IEEE Std 802.11ax-2021},
  year         = {2021}
}

@misc{ieee80211be,
  author       = {{IEEE}},
  title        = {{IEEE} Standard for Information Technology---Telecommunications and Information Exchange between Systems Local and Metropolitan Area Networks---Specific Requirements Part 11: Wireless {LAN} Medium Access Control ({MAC}) and Physical Layer ({PHY}) Specifications Amendment 8: Enhancements for Extremely High Throughput ({EHT})},
  howpublished = {IEEE Std 802.11be-2024},
  year         = {2024}
}

@techreport{etsi302307dvbs2x,
  author      = {{ETSI}},
  title       = {Digital Video Broadcasting ({DVB}); Second generation framing structure, channel coding and modulation systems for Broadcasting, Interactive Services, News Gathering and other broadband satellite applications; Part 2: {DVB-S2} Extensions ({DVB-S2X})},
  institution = {European Telecommunications Standards Institute (ETSI)},
  type        = {European Standard (EN)},
  number      = {302 307-2},
  note        = {V1.4.1},
  year        = {2024}
}

@inproceedings{brik2008radiometric,
  author    = {Brik, Vladimir and Banerjee, Suman and Gruteser, Marco and Oh, Sangho},
  title     = {Wireless device identification with radiometric signatures},
  booktitle = {Proc. ACM Int. Conf. on Mobile Computing and Networking (MobiCom)},
  address   = {San Francisco, CA, USA},
  pages     = {116--127},
  year      = {2008}
}

@article{danev2012physical,
  author  = {Danev, Boris and Zanetti, Davide and Capkun, Srdjan},
  title   = {On physical-layer identification of wireless devices},
  journal = {ACM Computing Surveys},
  volume  = {45},
  number  = {1},
  pages   = {6:1--6:29},
  month   = dec,
  year    = {2012}
}

@inproceedings{hutchins2011killchain,
  author    = {Hutchins, Eric M. and Cloppert, Michael J. and Amin, Rohan M.},
  title     = {Intelligence-driven computer network defense informed by analysis of adversary campaigns and intrusion kill chains},
  booktitle = {Proceedings of the 6th International Conference on Information Warfare and Security (ICIW)},
  pages     = {113--125},
  year      = {2011}
}

@article{amuru2015optimal,
  author  = {Amuru, SaiDhiraj and Buehrer, R. Michael},
  title   = {Optimal jamming against digital modulation},
  journal = {IEEE Transactions on Information Forensics and Security},
  volume  = {10},
  number  = {10},
  pages   = {2212--2224},
  month   = oct,
  year    = {2015}
}

@article{lichtman2016lte,
  author  = {Lichtman, Marc and Jover, Roger Piqueras and Labib, Mina and Rao, Raghunandan and Marojevic, Vuk and Reed, Jeffrey H.},
  title   = {{LTE/LTE-A} jamming, spoofing, and sniffing: threat assessment and mitigation},
  journal = {IEEE Communications Magazine},
  volume  = {54},
  number  = {4},
  pages   = {54--61},
  month   = apr,
  year    = {2016}
}

@inproceedings{vanhoef2014wifi,
  author    = {Vanhoef, Mathy and Piessens, Frank},
  title     = {Advanced {Wi-Fi} attacks using commodity hardware},
  booktitle = {Proceedings of the 30th Annual Computer Security Applications Conference (ACSAC)},
  pages     = {256--265},
  year      = {2014}
}

@inproceedings{wilhelm2011reactive,
  author    = {Wilhelm, Matthias and Martinovic, Ivan and Schmitt, Jens B. and Lenders, Vincent},
  title     = {Short paper: Reactive jamming in wireless networks: How realistic is the threat?},
  booktitle = {Proceedings of the 4th ACM Conference on Wireless Network Security (WiSec)},
  pages     = {47--52},
  year      = {2011}
}

@article{al-sada_mitre_2024,
    title = {{MITRE} {ATT}\&{CK}: {State} of the art and way forward},
    volume = {57},
    number = {1},
    journal = {ACM Computing Surveys},
    publisher = {ACM New York, NY},
    author = {Al-Sada, Bader and Sadighian, Alireza and Oligeri, Gabriele},
    year = {2024},
    pages = {1--37},
}

@inproceedings{oligeri_satprint_2024,
    address = {New York, NY, USA},
    series = {{SAC} '24},
    title = {{SatPrint}: {Satellite} {Link} {Fingerprinting}},
    isbn = {979-8-4007-0243-3},
    doi = {10.1145/3605098.3636011},
    booktitle = {Proceedings of the 39th {ACM}/{SIGAPP} {Symposium} on {Applied} {Computing}},
    publisher = {Association for Computing Machinery},
    author = {Oligeri, Gabriele and Sciancalepore, Savio and Sadighian, Alireza},
    month = may,
    year = {2024},
    pages = {177--185},
}

@inproceedings{irfan_shifting_2025,
    title = {Shifting {Signatures}: {The} {Ephemeral} {Nature} of the {Radio} {Fingerprint} on the {USRP} {X310}},
    issn = {2994-5895},
    doi = {10.1109/CNS66487.2025.11194974},
    booktitle = {2025 {IEEE} {Conference} on {Communications} and {Network} {Security} ({CNS})},
    author = {Irfan, Muhammad and Oligeri, Gabriele and Sciancalepore, Savio},
    month = sep,
    year = {2025},
    pages = {1--6},
}

@article{huso_frequency_2025,
    title = {Frequency {Matters}: {On} the {Impact} of {Carrier} {Frequency} on {Privacy} in {Radio} {Fingerprinting}},
    volume = {14},
    issn = {2162-2345},
    doi = {10.1109/LWC.2025.3558440},
    number = {7},
    journal = {IEEE Wireless Communications Letters},
    author = {Huso, Ingrid and Sciancalepore, Savio and Oligeri, Gabriele and Piro, Giuseppe and Boggia, Gennaro},
    month = jul,
    year = {2025},
    pages = {1904--1908},
}

@ARTICLE{kailath1967,
  author={Kailath, T.},
  journal={IEEE Transactions on Communication Technology}, 
  title={The Divergence and Bhattacharyya Distance Measures in Signal Selection}, 
  year={1967},
  volume={15},
  number={1},
  pages={52--60},
  doi={10.1109/TCOM.1967.1089532}}

@ARTICLE{swami2000,
  author={Swami, A. and Sadler, B.M.},
  journal={IEEE Transactions on Communications}, 
  title={Hierarchical digital modulation classification using cumulants}, 
  year={2000},
  volume={48},
  number={3},
  pages={416--429},
  doi={10.1109/26.837045}}

@article{Chen2023,
  author  = {Chen, Yanghong and Xu, Xiaodong and Qin, Xiaowei},
  title   = {An Open-Set Modulation Recognition Scheme With Deep Representation Learning},
  journal = {IEEE Communications Letters},
  volume  = {27},
  number  = {3},
  pages   = {851--855},
  year    = {2023},
  doi     = {10.1109/LCOMM.2023.3241388}
}

@article{Scheirer2013,
  author  = {Scheirer, Walter J. and de Rezende Rocha, Anderson and Sapkota, Archana and Boult, Terrance E.},
  title   = {Toward Open Set Recognition},
  journal = {IEEE Transactions on Pattern Analysis and Machine Intelligence},
  volume  = {35},
  number  = {7},
  pages   = {1757--1772},
  year    = {2013},
  doi     = {10.1109/TPAMI.2012.256}
}

@inproceedings{bendale2016openmax,
  author    = {Bendale, Abhijit and Boult, Terrance E.},
  title     = {Towards Open Set Deep Networks},
  booktitle = {Proceedings of the IEEE Conference on Computer Vision and Pattern Recognition (CVPR)},
  pages     = {1563--1572},
  year      = {2016},
  doi       = {10.1109/CVPR.2016.173}
}

@article{geng2021osrsurvey,
  author  = {Geng, Chuanxing and Huang, Sheng-Jun and Chen, Songcan},
  title   = {Recent Advances in Open Set Recognition: A Survey},
  journal = {IEEE Transactions on Pattern Analysis and Machine Intelligence},
  volume  = {43},
  number  = {10},
  pages   = {3614--3631},
  year    = {2021},
  doi     = {10.1109/TPAMI.2020.2981604}
}

@article{zhang2022ge2e,
  author  = {Zhang, Xinliang and Li, Tianyun and Gong, Pei and Liu, Renwei and Zha, Xiong and Tang, Wenqi},
  title   = {Open Set Recognition of Communication Signal Modulation Based on Deep Learning},
  journal = {IEEE Communications Letters},
  volume  = {26},
  number  = {7},
  pages   = {1588--1592},
  year    = {2022},
  doi     = {10.1109/LCOMM.2022.3174035}
}

@article{gong2022multitask,
  author  = {Gong, Jialiang and Qin, Xiaowei and Xu, Xiaodong},
  title   = {Multi-Task Based Deep Learning Approach for Open-Set Wireless Signal Identification in {ISM} Band},
  journal = {IEEE Transactions on Cognitive Communications and Networking},
  volume  = {8},
  number  = {1},
  pages   = {121--135},
  year    = {2022}
}

@article{zhang2025cir,
  author  = {Zhang, Ziwei and Zhu, Mengtao and Liu, Jiabin and Li, Yunjie and Wang, Shafei},
  title   = {Class Information-Guided Reconstruction for Automatic Modulation Open-Set Recognition},
  journal = {IEEE Transactions on Cognitive Communications and Networking},
  volume  = {11},
  number  = {2},
  pages   = {1103--1118},
  year    = {2025},
  doi     = {10.1109/TCCN.2024.3460769}
}

@article{ali2019mqam,
  author  = {Ali, Ahmed K. and Er{\c{c}}elebi, Ergun},
  title   = {An {M-QAM} Signal Modulation Recognition Algorithm in {AWGN} Channel},
  journal = {Scientific Programming},
  volume  = {2019},
  pages   = {1--17},
  note    = {Article ID 6752694},
  year    = {2019},
  doi     = {10.1155/2019/6752694}
}

@article{rajendran2019saife,
  author  = {Rajendran, Sreeraj and Meert, Wannes and Lenders, Vincent and Pollin, Sofie},
  title   = {Unsupervised Wireless Spectrum Anomaly Detection With Interpretable Features},
  journal = {IEEE Transactions on Cognitive Communications and Networking},
  volume  = {5},
  number  = {3},
  pages   = {637--647},
  year    = {2019},
  doi     = {10.1109/TCCN.2019.2911524}
}

@article{pirayesh2022jamming,
  author  = {Pirayesh, Hossein and Zeng, Huacheng},
  title   = {Jamming Attacks and Anti-Jamming Strategies in Wireless Networks: A Comprehensive Survey},
  journal = {IEEE Communications Surveys \& Tutorials},
  volume  = {24},
  number  = {2},
  pages   = {767--809},
  year    = {2022},
  doi     = {10.1109/COMST.2022.3159185}
}

@inproceedings{boegner2022sig53,
  author    = {Boegner, Luke and Gulati, Manbir and Vanhoy, Garrett and Vallance, Phillip and Comar, Bradley and Kokalj-Filipovic, Silvija and Lennon, Craig and Miller, Robert D.},
  title     = {Large Scale Radio Frequency Signal Classification},
  booktitle = {Proceedings of the GNU Radio Conference},
  volume    = {7},
  year      = {2022},
  note      = {arXiv:2207.09918},
  url       = {https://pubs.gnuradio.org/index.php/grcon/article/view/132}
}

@article{zhu2025convmamba,
  author  = {Zhu, Enguo and Li, Ran and Ren, Yi and Lu, Jizhe and Tang, Lu and Huang, Tiancong},
  title   = {Modulation Recognition Algorithm for Long-Sequence, High-Order Modulated Signals Based on {Mamba} Architecture},
  journal = {Applied Sciences},
  volume  = {15},
  number  = {17},
  pages   = {9805},
  year    = {2025},
  doi     = {10.3390/app15179805}
}

@inproceedings{kim2024ofdm,
  author    = {Kim, Byungjun and Mecklenbr{\"a}uker, Christoph and Gerstoft, Peter},
  title     = {Deep Learning-based Modulation Classification of Practical {OFDM} Signals for Spectrum Sensing},
  booktitle = {Proceedings of the IEEE Conference on Computer Communications (INFOCOM)},
  pages     = {1611--1620},
  year      = {2024},
  doi       = {10.1109/INFOCOM52122.2024.10621421}
}

@article{abdelmutalab2016hpc,
  author  = {Abdelmutalab, Ameen and Assaleh, Khaled and El-Tarhuni, Mohamed},
  title   = {Automatic modulation classification based on high order cumulants and hierarchical polynomial classifiers},
  journal = {Physical Communication},
  pages   = {10--18},
  year    = {2016},
  doi     = {10.1016/j.phycom.2016.08.001}
}

@ARTICLE{yan2019graph,
  author={Yan, Xiao and Zhang, Guoyu and Wu, Hsiao-Chun},
  journal={IEEE Communications Letters}, 
  title={A Novel Automatic Modulation Classifier Using Graph-Based Constellation Analysis for  ${M}$ -ary QAM}, 
  year={2019},
  volume={23},
  number={2},
  pages={298-301},
  doi={10.1109/LCOMM.2018.2889084}}

@article{yalcinkaya2024hossvm,
  author  = {Yalcinkaya, Bengisu and Coruk, Remziye Busra and Kara, Ali and Tora, Hakan},
  title   = {Hierarchical Classification of Analog and Digital Modulation Schemes Using Higher-Order Statistics and Support Vector Machines},
  journal = {Wireless Personal Communications},
  volume  = {136},
  number  = {2},
  pages   = {827--847},
  year    = {2024},
  doi     = {10.1007/s11277-024-11285-y}
}

@article{liu2022representation,
  author  = {Liu, Xueyuan and Li, Carol Jingyi and Jin, Craig T. and Leong, Philip H. W.},
  title   = {Wireless Signal Representation Techniques for Automatic Modulation Classification},
  journal = {IEEE Access},
  volume  = {10},
  pages   = {84166--84187},
  year    = {2022},
  doi     = {10.1109/ACCESS.2022.3197224}
}

@article{zhang2023hocan,
  author={Zhang, Duona and Lu, Yuanyao and Li, Yundong and Ding, Wenrui and Zhang, Baochang},
  journal={IEEE Transactions on Wireless Communications}, 
  title={High-Order Convolutional Attention Networks for Automatic Modulation Classification in Communication}, 
  year={2023},
  volume={22},
  number={7},
  pages={4600-4610},
  doi={10.1109/TWC.2022.3227518}}

@article{zha2023gan,
  author  = {Zha, Yanping and Wang, Hongjun and Shen, Zhexian and Shi, Yingchun and Shu, Feng},
  title   = {Intelligent identification technology for high-order digital modulation signals under low signal-to-noise ratio conditions},
  journal = {IET Signal Processing},
  volume  = {17},
  number  = {2},
  year    = {2023}
}

@article{lu2017mimosdr,
  author  = {Lu, Xintong and Ni, Luyao and Jin, Shi and Wen, Chao-Kai and Lu, Wen-Jun},
  title   = {{SDR} Implementation of a Real-Time Testbed for Future Multi-Antenna Smartphone Applications},
  journal = {IEEE Access},
  volume  = {5},
  pages   = {19761--19772},
  year    = {2017},
  doi     = {10.1109/ACCESS.2017.2751622}
}

@inproceedings{liu2023mmwave,
  author    = {Liu, Keng-Hwa and Hong, Kai-Yun and Deng, Juinn-Horng},
  title     = {Design and Verification of High-Order {QAM} Transceiver Systems for {mmWave} {SDRs} under Large Delay Multipath and High Frequency Offset Effects},
  booktitle = {Proceedings of the VTS Asia Pacific Wireless Communications Symposium (APWCS)},
  pages     = {1--4},
  year      = {2023}
}

@article{alashqar2023coding,
  author  = {Alashqar, Anas and Alkasassbeh, Jawdat and Mesleh, Raed and Al-Qaisi, Aws},
  title   = {{SDR} implementation and real-time performance evaluation of {5G} channel coding techniques},
  journal = {AEU -- International Journal of Electronics and Communications},
  year    = {2023}
}

@INPROCEEDINGS{dirqam,
  author={Shaha, Apurv and Nguyen, Duy H. N. and Kumar, Sunil},
  booktitle={2017 IEEE 8th Annual Ubiquitous Computing, Electronics and Mobile Communication Conference (UEMCON)}, 
  title={Implementing directional Tx-Rx of high modulation QAM signaling with SDR testbed}, 
  year={2017},
  volume={},
  number={},
  pages={484-490},
  doi={10.1109/UEMCON.2017.8249096}}

@INPROCEEDINGS{adaptqam,
  author={B K, Hemalatha and Kulkarni, Archana R},
  booktitle={2025 International Conference on Innovations in Intelligent Systems: Advancements in Computing, Communication, and Cybersecurity (ISAC3)}, 
  title={Analysis of Adaptive M-Ary QAM Modems for High Data Rate Transmission in Software-Defined Radio}, 
  year={2025},
  volume={},
  number={},
  pages={1-6},
  doi={10.1109/ISAC364032.2025.11156217}}

@article{gao2019dlss,
  author  = {Gao, Jiabao and Yi, Xuemei and Zhong, Caijun and Chen, Xiaoming and Zhang, Zhaoyang},
  title   = {Deep Learning for Spectrum Sensing},
  journal = {IEEE Wireless Communications Letters},
  volume  = {8},
  number  = {6},
  pages   = {1727--1730},
  year    = {2019},
  doi     = {10.1109/LWC.2019.2939314}
}

\end{document}